\documentclass[aps,prb,twocolumn,10pt,superscriptaddress,floatfix,longbibliography]{revtex4-2}

\usepackage{amsmath,amssymb}
\usepackage{bm}
\usepackage{graphicx}
\usepackage{array}
\usepackage{ragged2e}
\usepackage{booktabs}
\usepackage{multirow}
\usepackage{xcolor}

\usepackage{microtype}
\usepackage{xurl}
\usepackage[colorlinks=true,linkcolor=blue,citecolor=blue,urlcolor=blue]{hyperref}
\begin{document}

\title{Understanding Raman spectra from zone-folding: \\
 chalcopyrite and CuAu phases of CuInSe$_2$ and CuInS$_2$}

\author{Jorge Serrano}
\email{jorge.serrano@csic.es}
\affiliation{Institute of Microelectronics of Barcelona
(IMB-CNM, CSIC), 08193 Barcelona, Spain}

\author{Sandeep Kumar}
\altaffiliation[Present address: ]{Bundesanstalt f\"ur Materialforschung und
\mbox{-pr\"ufung} (BAM), 12205 Berlin, Germany}
\affiliation{Department of Physics and Materials Science,
University of Luxembourg, 1511 Luxembourg, Luxembourg}

\author{Andrés Hidalgo}
\affiliation{Department of Physics and Materials Science,
University of Luxembourg, 1511 Luxembourg, Luxembourg}

\author{Ludger Wirtz}
\email{ludger.wirtz@uni.lu}
\affiliation{Department of Physics and Materials Science,
University of Luxembourg, 1511 Luxembourg, Luxembourg}

\date{\today}

\begin{abstract}
Thin films of the photovoltaic absorbers CuInSe$_2$ and CuInS$_2$ may contain
domains of the metastable CuAu (CA) cation ordering alongside the stable
chalcopyrite (CH) structure. Raman spectroscopy distinguishes the two phases by
their dominant, totally symmetric $A_1$ modes, measured at 173 (CH) and
183~cm$^{-1}$ (CA) in CuInSe$_2$ and at 290 and 305~cm$^{-1}$ in
CuInS$_2$~[\'Alvarez-Garc\'ia \textit{et al.}, Phys.\ Rev.\ B \textbf{71},
054303 (2005)]. We show that this frequency difference is inherited from the
phonon dispersions of the zinc-blende parents ZnSe and ZnS. The $A_1$ modes are
folded zone-boundary phonons in which only the anions move: the $X_z$ mode in CA
and the $W$ mode in CH. \textit{Ab initio} calculations with the HSE06 hybrid
functional, performed for the ternary compounds and their parents in identical
supercells, reproduce the measured $A_1$ frequencies to within 5~cm$^{-1}$ and
show that each $A_1$ mode projects 100\% onto its parent mode. The parent thus
sets the order of the two lines and the approximate size of their separation. By
interpolating masses, force constants, and Raman tensors separately between
parent and ternary compound, we show that the folded modes owe their large Raman
intensity mainly to the change in the atomic Raman tensors of the anions. Calculations for
CuGaSe$_2$ and CuGaS$_2$, the gallium end members of the Cu(In,Ga)(Se,S)$_2$
absorber alloys, confirm this picture and predict larger CH--CA separations of 16
and 26~cm$^{-1}$. An interactive viewer lets the reader follow the spectra from
parent to ternary compound and from indium to gallium. The analysis can be
extended to other ordered ternary semiconductors derived from zinc-blende or
wurtzite parents.
\end{abstract}

\maketitle

\section{Introduction}
\label{sec:intro}

Ternary chalcopyrite semiconductors of the type $A^{\rm I}B^{\rm III}C_2^{\rm
VI}$, with CuInSe$_2$ and CuInS$_2$ as the best-known members, are the
absorber materials of one of the most efficient thin-film photovoltaic
technologies~\cite{scheer2011chalcogenide,Siebentritt2017,Siebentritt2023,Chirila2013,Jackson2016,Nakamura2019,Keller2024},
with wide-gap sulfides and low-gap selenides as candidate top and bottom
cells of tandem devices~\cite{Hiroi2016,Shukla2021,Adeleye2025,Jost2022,Weiss2025}.
Members of the family such as AgGaS$_2$ and AgGaSe$_2$ are also used as
nonlinear optical crystals for mid-infrared frequency
conversion~\cite{Boyd1972,Petrov2015}, and colloidal CuInS$_2$
nanocrystals are used as cadmium-free emitters in light-emitting devices and
luminescent solar concentrators~\cite{Leach2016,Meinardi2015,Moodelly2019}.

\begin{figure*}[tbp]
\includegraphics[width=0.843\textwidth]{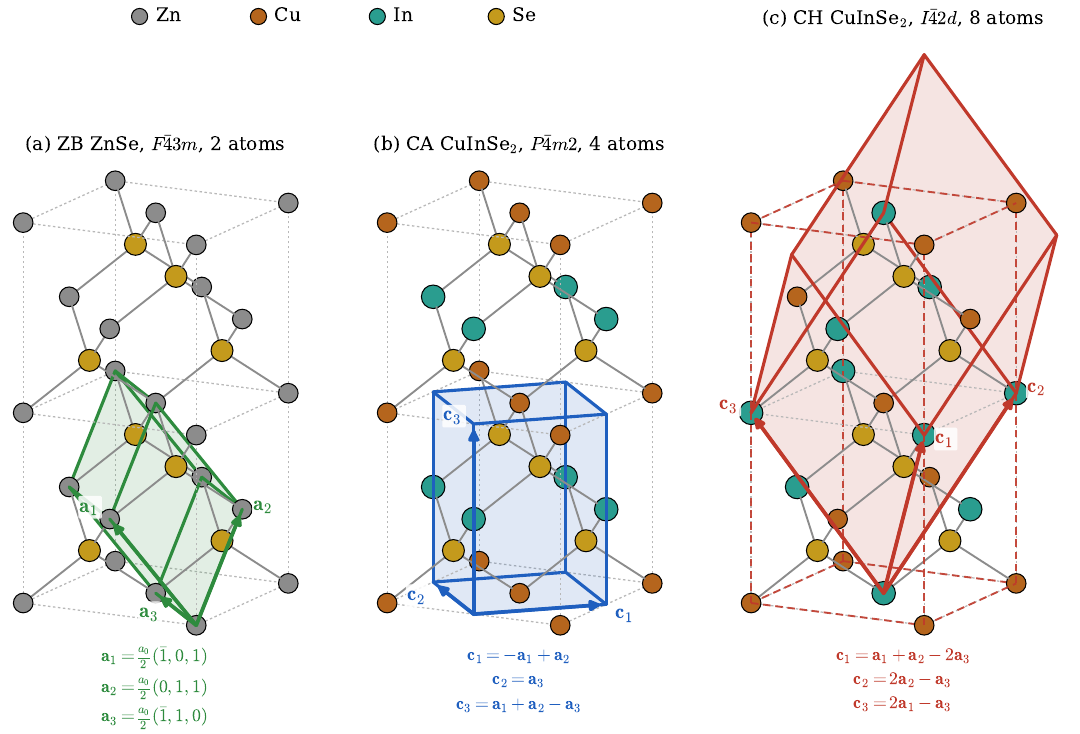}
\caption{\label{fig:realspace}
Construction of the CA and CH cells from the zinc-blende parent, shown in
the same $a_0\times a_0\times 2a_0$ block (two ZB cubes, dotted) of the ideal
crystal ($u=\tfrac14$, $\eta=1$). (a)~ZB ZnSe with the fcc primitive cell
of Eq.~\eqref{eq:fcc} (green). (b)~CA CuInSe$_2$: alternating Cu and In
$(001)$ layers; tetragonal cell of Eq.~\eqref{eq:CAnative} (blue). (c)~CH
CuInSe$_2$: Cu/In checkerboard layers, interchanged between layers $a_0$
apart; conventional cell dashed, body-centered primitive cell of
Eq.~\eqref{eq:CHnative} (red), a sheared parallelepiped that extends beyond
the block. The relations below the panels are the rows of the supercell
matrices, Eq.~\eqref{eq:Mmatrices}. A rotatable version is in Sec.~1 of the
interactive viewer~\cite{InteractiveSM}.}
\end{figure*}

Structurally, CuInSe$_2$ and CuInS$_2$ derive
from the zinc-blende (ZB) II--VI binaries ZnSe and ZnS: pairs of group-II
cations are replaced by one group-I (Cu) and one group-III (In) cation, which
keeps the average valence, while the anion sublattice is preserved except for a
small tetragonal distortion and anion displacement
(Table~\ref{tab:structures})~\cite{Schorr2005,Schorr2007}.
Among the possible arrangements of Cu and In on the fcc cation sublattice,
those in which every anion has two Cu and two In nearest neighbors have the
lowest energies~\cite{Wei1992,Wei1999}: each anion then receives exactly two
electrons from its four neighbors ($2\times\frac14 + 2\times\frac34$), so
that the octet rule is fulfilled locally. Two such orderings are relevant here. In
the chalcopyrite (CH) structure (space group $I\bar 4 2d$), each $(001)$
cation plane is a checkerboard of Cu and In, and Cu and In are
interchanged between planes separated by $a_0$ (every second cation plane),
so that the conventional cell is doubled along $[001]$ ($c\approx 2a$). In the CuAu (CA) structure ($P\bar 4
m2$), pure Cu and pure In $(001)$ planes alternate. CH is the ground state,
but CA lies only about 2~meV per atom higher in energy in both
CuInSe$_2$ and CuInS$_2$~\cite{Wei1999}, and CA domains are readily formed during
growth~\cite{Stanbery2002,AlvarezGarcia2005}. Such metastable domains
degrade the optoelectronic properties of the films: in CuInS$_2$ solar
cells, a broadening of the $A_1$ Raman line towards the CA mode correlates
with a reduced open-circuit voltage and fill
factor~\cite{Rudigier2003,AlvarezGarcia2003}. A reliable way of detecting
CA domains is therefore of practical as well as fundamental interest.

Raman spectroscopy offers such a probe. The Raman and infrared
spectra of chalcopyrite CuInSe$_2$ have been studied for
decades~\cite{Neumann1983IR,Tanino1992,Rincon1992}, including the alloy series
(CuInSe$_2$)$_{1-x}$(2ZnSe)$_x$ that connects the compound to its
zinc-blende parent~\cite{Gan1976}, and the zone-center modes of CuInS$_2$
and related sulfides have been characterized as well~\cite{Koschel1975}. The spectra of both compounds are dominated
by the totally symmetric $A_1$ mode, in which only the anions move. In
epitaxial and polycrystalline films, an additional band is frequently
observed at the high-frequency side of this
line~\cite{Tanino1992,witte2008raman,Stanbery2002,AlvarezGarcia2002,Rudigier2003}. The decisive study is
that of \'Alvarez-Garc\'ia \textit{et al.}~\cite{AlvarezGarcia2005}, which
combined electron diffraction, x-ray diffraction and Raman scattering on
epitaxial layers of both compounds. They established that the additional
band stems from CA-ordered domains coexisting with the CH matrix, that its
relative intensity follows the CA volume fraction, and that it is the
totally symmetric $A_1$ mode of the CA lattice. The CA $A_1$ line lies at
183~cm$^{-1}$ in CuInSe$_2$, compared with 173~cm$^{-1}$ for the CH $A_1$
line, and at 305~cm$^{-1}$ in CuInS$_2$, compared with
290~cm$^{-1}$~\cite{AlvarezGarcia2005}; its totally symmetric character
was confirmed by polarized measurements~\cite{Stanbery2002,AlvarezGarcia2005}.

The size of this frequency difference, however, has so far only been reproduced, not
explained. In Ref.~\cite{AlvarezGarcia2005} it was obtained
with a valence force-field model fitted to the CH spectra and with frozen-phonon
calculations of the two $A_1$ modes, and it was attributed qualitatively to
the different anion displacement patterns: along the tetragonal axis in CA,
which bends the bonds more strongly, and within the basal plane in CH. The
CH modes were labeled by the zinc-blende wave vectors ($\Gamma$, $X$, $W$)
from which they derive, but no such assignment was made for the CA phase,
and the difference was not related to the phonons of the common binary
parent. Earlier first-principles studies of the
lattice dynamics of CuInSe$_2$ cover the zone-center modes~\cite{parlak2002ab,Postnikov2004}
and the phonon dispersion~\cite{Lazewski1999} of the CH phase, which was
measured along [100] and [001] by inelastic neutron scattering~\cite{Derollez1999},
as well as the CA phase~\cite{Lazewski2003}, but they were not used to
address this question. A further difficulty is that semilocal functionals
strongly underestimate the band gaps of the Cu chalcopyrites and close the
gap of CuInSe$_2$ (experimental value 1.0~eV~\cite{neumann1986optical})
completely~\cite{Vidal2010,Pohl2013}: they place the Cu $3d$ states too
high, and their strong hybridization with the anion $p$
states~\cite{PhysRevB.5.5003,Jaffe1983} then pushes the valence-band
maximum up. A vanishing gap makes the dielectric response unreliable, and
with it the Raman tensors and the LO--TO splitting.

In this paper we show that the frequency difference has a simple origin in the phonon
dispersion of the binary parent. Because CH and CA are commensurate
superstructures of the same ZB lattice, their zone-center phonons are built
from the ZB phonons at the wave vectors that fold onto their $\Gamma$ point.
Explicit zone folding shows that these are $\Gamma$ and $X_z$ (the $X$
point along the ordering axis) for the CA cell, and $\Gamma$, $X_z$ and two
$W$ points, $W$ and $W'$, for the CH cell. Modes of equal symmetry from different wave
vectors can mix, but the $A_1$ mode of each cell derives from a single wave
vector, and neither can come from the ZB $\Gamma$ point. The CA $A_1$
mode is the folded $X_z$ phonon in which only the anions move, i.e., the
longitudinal $X$-point mode of the parent (LA in ZnSe, where the anion is
the heavier atom, and LO in ZnS), whereas the CH $A_1$
mode is the anion-only phonon of the $W$ point, in agreement with the zinc-blende
labels in Ref.~\cite{AlvarezGarcia2005}. The same reference
also lists the $X$-point anion mode, as a silent $A_2$ mode of CH; it is this
mode that becomes the Raman-active $A_1$ mode of CA. The two $A_1$ lines therefore inherit the
frequency difference between the anion modes at $X_z$ and $W$ of the
respective parent, ZnSe or ZnS, so that the parent fixes the order of the
two lines and the approximate size of their separation. In both parents the $X_z$ anion mode lies above the $W$ anion mode,
and the difference is larger in ZnS, where the $X_z$ anion mode belongs to the
optical rather than the acoustic branch. Since the cations are at rest in
both modes, the cation substitution acts only through the force constants: in the
indium compounds it lowers both lines and reduces their separation by 15--20\%, but
does not change their order.

We put this picture on a quantitative basis with hybrid-functional (HSE06)
calculations~\cite{Heyd2003,Krukau2006} of the zone-center phonons and Raman
tensors of CuInSe$_2$ and CuInS$_2$ in both orderings, and of their binary
parents in exactly the same supercells. The calculated $A_1$ frequencies
agree with experiment to within 5~cm$^{-1}$, and their separations follow
those of the parents. Because parent and ternary compound share the same
cell, every mode of the ordered structure can be projected onto the folded
modes of the parent, which confirms the zone-folding assignment. By
interpolating separately the masses, the force constants and the Raman
tensors between parent and ternary compound, we show that the strong Raman
intensity of the folded modes stems from the change of the atomic Raman
tensors of the anions. These findings are also relevant to the quaternary chalcopyrite alloys
CuIn$_{1-x}$Ga$_x$Se$_2$ and CuIn$_{1-x}$Ga$_x$S$_2$, which are used as
absorbers in high-efficiency thin-film solar cells~\cite{Ramanujam2017Jun,Shukla2021}.
An interactive viewer, provided as Supplemental
Material~\cite{InteractiveSM}, shows the supercells, the phonon dispersions
and animated phonon modes, follows the Raman spectrum continuously from the
parent to the ternary compound, gives the polarized spectra of oriented
samples, and interpolates the spectra from the indium to the gallium
compounds.

The paper is organized as follows. Section~\ref{sec:methods} describes the
structures, the supercell and zone-folding relations and the symmetry
correlation that determines the origin of the $A_1$ modes, shows where the
two parent modes lie in the phonon dispersions of ZnSe and ZnS, and introduces
the interpolation between parent and ternary compound. The results of the HSE06 calculations are presented
in Sec.~\ref{sec:results}: zone-center phonons and Raman spectra of both
orderings of both compounds, the projection onto the parent modes, and the
separate roles of masses, force constants and Raman tensors.
Section~\ref{sec:concl} concludes. The computational details are given in
Appendix~\ref{app:comp}, the electronic band structures and the
phonon dispersions of the ordered compounds in
Appendices~\ref{app:bands} and \ref{app:disp}, respectively, and
Appendix~\ref{app:family} presents the Raman spectra of CuGaSe$_2$ and
CuGaS$_2$ and discusses In/Ga alloying.

\section{Zone folding and computational methods}
\label{sec:methods}

\subsection{Structural setting and supercell matrices}
\label{sec:supercell}

The chalcopyrite (CH, space group $I\bar 4 2d$, No.~122) and CuAu-ordered
(CA, space group $P\bar 4 m2$, No.~115) phases of CuInSe$_2$ are obtained by
ordering Cu and In on the cation sublattice of the zinc-blende (ZB) parent
ZnSe ($F\bar 4 3m$, No.~216)~\cite{Wei1999,Stanbery2002,AlvarezGarcia2005}.
Writing the ZB conventional cube edge as $a_0$, the fcc primitive
vectors are
\begin{equation}
\bm a_1=\tfrac{a_0}{2}(-1,0,1),\quad
\bm a_2=\tfrac{a_0}{2}(0,1,1),\quad
\bm a_3=\tfrac{a_0}{2}(-1,1,0).
\label{eq:fcc}
\end{equation}
The primitive cells of the two ordered phases are those used in our
calculations (Appendix~\ref{app:comp}). For the CA phase,
\begin{equation}
\bm c_1=\tfrac{a_0}{\sqrt2}(1,0,0),\;\;
\bm c_2=\tfrac{a_0}{\sqrt2}(0,1,0),\;\;
\bm c_3=a_0(0,0,1),
\label{eq:CAnative}
\end{equation}
expressed in the tetragonal frame of the CA cell, which is rotated by
$45^\circ$ about $[001]$ with respect to the parent cubic axes; in the
parent frame these vectors read $\bm c_1=\tfrac{a_0}{2}(1,1,0)$,
$\bm c_2=\tfrac{a_0}{2}(-1,1,0)$, $\bm c_3=a_0(0,0,1)$, and all folding
statements below refer to this common frame. For the CH phase,
\begin{equation}
\bm c_1=\tfrac{a_0}{2}(1,-1,2),\;\;
\bm c_2=\tfrac{a_0}{2}(1,1,2),\;\;
\bm c_3=\tfrac{a_0}{2}(-1,-1,2),
\label{eq:CHnative}
\end{equation}
already given in the parent frame. This is a primitive cell of the
body-centered tetragonal chalcopyrite lattice with $a=a_0$ and $c=2a_0$,
of volume $a_0^3$, and encodes the familiar ``doubling along $[001]$'' of
the chalcopyrite cell relative to ZB~\cite{Derollez1999}. On the primitive
basis of Eq.~\eqref{eq:fcc} (rows = ordered-phase translations expressed as
integer combinations of $\bm a_1,\bm a_2,\bm a_3$), the two ordered cells
are generated by the integer supercell matrices
\begin{equation}
M_{\mathrm{CA}}=
\begin{pmatrix} -1&1&0\\ 0&0&1\\ 1&1&-1\end{pmatrix},
\qquad
M_{\mathrm{CH}}=
\begin{pmatrix} 1&1&-2\\ 0&2&-1\\ 2&0&-1\end{pmatrix},
\label{eq:Mmatrices}
\end{equation}
with $|\det M_{\mathrm{CA}}|=2$ and $|\det M_{\mathrm{CH}}|=4$. The
determinants are exactly the number of ZB primitive cells contained in each
ordered primitive cell, giving $4$ atoms ($12$ modes) for CA and $8$ atoms
($24$ modes) for CH.

\subsection{Atomic geometries and cation decorations}
\label{sec:geometries}

All three structures share the same ideal anion sublattice and the same fcc
cation sublattice; they differ only in the chemical ``decoration'' of the
cation sites. Their geometries can therefore be specified in a single
Cartesian frame (coordinates in units of $a_0$, origin on a cation site),
as visualized in Fig.~\ref{fig:realspace}, where the cells of
Eqs.~\eqref{eq:fcc}--\eqref{eq:CHnative} are drawn on the same
$a_0\times a_0\times 2a_0$ block of the common sublattices, each with the
cation decoration of its phase. In the ZB parent the two-atom basis is a cation at
$(0,0,0)$ and an anion at $\tfrac14(1,1,1)$, the anion occupying the ideal
tetrahedral site.

In the \emph{CA} structure the cation decoration consists of alternating
pure-Cu and pure-In $(001)$ layers with period $a_0$: Cu occupies the
cation sites at $z\in\mathbb{Z}$ and In those at $z\in\mathbb{Z}+\tfrac12$.
In the tetragonal cell of Eq.~\eqref{eq:CAnative} the four-atom
basis is Cu at Wyckoff site $1a$ $(0,0,0)$ and In at $1c$
$(\tfrac12,\tfrac12,\tfrac12)$ of $P\bar4m2$, with the two Se on the Wyckoff position $2g$
$\{(\tfrac12,0,z_{\mathrm{Se}}),(0,\tfrac12,-z_{\mathrm{Se}})\}$
where $z_{\mathrm{Se}}$ may deviate from the ideal value $\tfrac14$.
In the \emph{CH} structure each cation $(001)$ layer is an in-plane
checkerboard of Cu and In, and the Cu/In assignment is interchanged
between cation layers a distance $a_0$ apart along $[001]$ (every second
layer). 

Throughout the zone-folding analysis both ordered phases are treated as
\emph{exact} commensurate superstructures of the ZB parent: the tetragonal
strain is set to $\eta=c/(2a_0)=1$ (CH) and $\eta=c/a_0=1$ (CA), and the anion sits
at the ideal site ($u=\tfrac14$). The physical structures deviate from
this idealization -- $\eta\neq1$ and an anion displacement
$u\neq\tfrac14$ -- but these relaxations, which are fully included in the
HSE06 calculations (Table~\ref{tab:structures}), affect only the mode frequencies
and not the folding relations of Sec.~\ref{sec:folding}, which depend on
translational symmetry alone.

\begin{table}
\caption{Relaxed HSE06 structures compared with experiment. $a_0$: in-plane lattice
parameter referred to the ZB cube ($a_0=a$ for CH, $a_0=\sqrt2\,a_t$ for CA,
with $a$ and $a_t$ the tetragonal in-plane parameters); $c$: tetragonal
axis; $\eta=c/(2a_0)$ (CH) and $c/a_0$ (CA); $u$: anion coordinate in
$(u,\tfrac14,\tfrac18)$ (CH); $z$: anion height above the Cu plane in units
of $c$ (CA). Ideal values: $\eta=1$, $u=z=\tfrac14$. Lengths in \AA.
Experimental values (room temperature) from
Refs.~\cite{Paszkowicz2004} (CuInSe$_2$), \cite{Abrahams1973} (CuInS$_2$)
and \cite{Madelung2004} (ZnSe, ZnS).}
\label{tab:structures}
\begin{ruledtabular}
\begin{tabular}{llcccc}
Compound & Phase & $a_0$ & $c$ & $\eta$ & $u$ or $z$ \\
\colrule
\multicolumn{6}{c}{HSE06} \\
CuInSe$_2$ & CH & 5.836 & 11.727 & 1.0046 & 0.2265 \\
CuInSe$_2$ & CA & 5.855 & 5.821  & 0.9942 & 0.2259 \\
CuInS$_2$  & CH & 5.555 & 11.198 & 1.0079 & 0.2288 \\
CuInS$_2$  & CA & 5.590 & 5.525  & 0.9884 & 0.2282 \\
ZnSe       & ZB & 5.697 & ---    & ---    & ---    \\
ZnS        & ZB & 5.419 & ---    & ---    & ---    \\
\colrule
\multicolumn{6}{c}{Experiment} \\
CuInSe$_2$ & CH & 5.781 & 11.619 & 1.0048 & 0.2271 \\
CuInS$_2$  & CH & 5.523 & 11.133 & 1.0079 & 0.2295 \\
ZnSe       & ZB & 5.668 & ---    & ---    & ---    \\
ZnS        & ZB & 5.410 & ---    & ---    & ---    \\
\end{tabular}
\end{ruledtabular}
\end{table}

\subsection{Reciprocal space: which ZB points fold to \texorpdfstring{$\Gamma$}{Γ}}
\label{sec:folding}

A wave vector $\bm k$ of the ZB Brillouin zone (BZ) folds onto $\Gamma$ of an
ordered phase if and only if $\bm k\!\cdot\!\bm t\in 2\pi\mathbb{Z}$ for every
primitive translation $\bm t$ of that phase.
The rows of
$M_{\mathrm{CA}}^{-\mathsf T}$ and $M_{\mathrm{CH}}^{-\mathsf T}$ are the
primitive reciprocal vectors of the ordered phases in the reciprocal basis of
Eq.~\eqref{eq:fcc}. Up to ZB reciprocal-lattice vectors, they generate the
following points, given here in Cartesian components along the cubic axes of
the parent, in units of $2\pi/a_0$:
\begin{align}
\mathrm{CA}:&\quad \{\Gamma,\;X_z\},
   \quad X_z=(0,0,1),
 \label{eq:CAfold}\\
\mathrm{CH}:&\quad \{\Gamma,\;X_z,\;W,\;W'\},
   \quad W=(0,1,\tfrac12),\;W'=(1,0,\tfrac12).
    \label{eq:CHfold}
\end{align}
Since the CA and CH cells contain two and four ZB cells ($|\det M|$),
exactly one and three ZB points besides $\Gamma$ fold onto $\Gamma$. Together with
$\Gamma$ itself, they carry $6\times2=12$ and $6\times4=24$ modes, which are
all the $\Gamma$ modes of the ordered cells. Two facts are decisive.
First, $X_z$, the ZB $X$ point along the $[001]$ ordering axis, folds to
$\Gamma$ in \emph{both} phases. 
Second, the ZB point $L=(\tfrac12,\tfrac12,\tfrac12)$
does not fold onto $\Gamma$ in either phase; it would do so in the
CuPt structure, in which the cations are ordered along $[111]$.
The in-plane points $X_x,X_y$ map in both phases onto the
zone-boundary point $M$ of the ordered phase.

\begin{figure*}[tbp]
\includegraphics[width=\textwidth]{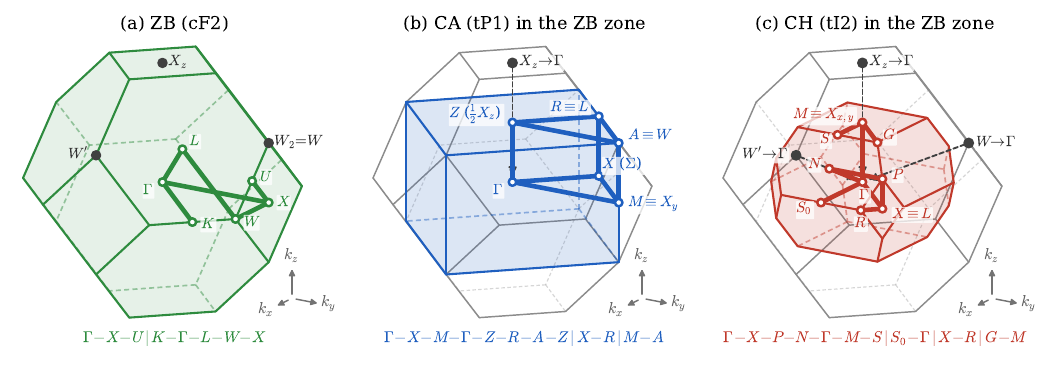}
\caption{\label{fig:bz}
First Brillouin zones and standard \textsc{SeeK-path} $\bm k$
paths~\cite{Hinuma2017} in the common parent cubic frame. (a)~ZB (fcc,
cF2); dark dots mark the points $X_z$, $W$ and $W'$ that fold onto $\Gamma$
in the ordered phases. (b)~CA (tP1) and (c)~CH (tI2) zones inside the ZB
zone (gray), to the same scale. Dashed arrows: reciprocal-lattice vectors of
the ordered phase that fold $X_z$, $W$ and $W'$ onto $\Gamma$
[Eqs.~\eqref{eq:CAfold} and \eqref{eq:CHfold}]; each high-symmetry point is
labeled with the ZB point it coincides with ($\equiv$) or the ZB line it
lies on. A rotatable version is provided in Sec.~1 of the interactive viewer
of the Supplemental Material~\cite{InteractiveSM}.}
\end{figure*}

Figure~\ref{fig:bz} shows the three Brillouin zones in the common parent
frame, the CA and CH zones (volumes $\tfrac12$ and $\tfrac14$ of the ZB
zone) nested inside the ZB zone, with the standard \textsc{SeeK-path}
paths~\cite{Hinuma2017,Togo2024spglib}. Each point of an ordered phase
coincides with $|\det M|$ points of the ZB zone; for CA, $M\equiv X_{x,y}$,
$A\equiv W$ and $R\equiv L$, and for CH, $M\equiv X_{x,y}$ and $X\equiv L$.
Bands and phonon dispersions of the ordered phases along these paths can
therefore be unfolded unambiguously onto the parent. The figure uses the
ideal $c=2a$; for the relaxed cells of Table~\ref{tab:structures} the
$c/a$-dependent points of the tI2 zone shift by at most $0.002$ in
fractional coordinates.

\subsection{Phonons at \texorpdfstring{$\Gamma$}{Γ}: correlation \texorpdfstring{$T_d\!\to\!D_{2d}$}{Td to D2d} and the origin of the \texorpdfstring{$A_1$}{A1} modes}
\label{sec:correlation}

We now apply the folding to the phonons. The Raman spectra of both ordered
phases are dominated by the totally symmetric $A_1$ mode, and the CA and CH
$A_1$ lines are the two lines by which the phases are distinguished
experimentally (Sec.~\ref{sec:intro}). The question is therefore from which
parent phonons these two modes derive. Each ZB wave vector that folds onto
$\Gamma$ contributes the six phonon modes of the two-atom ZB cell at that wave
vector, and the lower symmetry of the ordered phase sorts them into
irreducible representations of its point group $D_{2d}$.
At $\Gamma$ of ZB these six modes are the acoustic and optic triplets, both
of $T_2$ symmetry; under the descent to $D_{2d}$, common to both ordered
phases, one has $T_2\!\to\!B_2+E$, so the $\Gamma$ contribution is
$2B_2+2E$ and carries \emph{no} $A_1$ character. The $A_1$ modes of the
ordered phases are therefore necessarily of zone-boundary origin. Reducing
the folded modes at $X_z$ and at the $\{W,W'\}$ star in the same way gives
\begin{align}
\mathrm{CA}:&\quad X_z\to A_1+B_2+2E,
   \label{eq:CAirr}\\
\mathrm{CH}:&\quad X_z\to A_2+B_1+2E,
   \label{eq:CHirr}\\
&\quad \{W,W'\}\to A_1+A_2+2B_1+2B_2+3E,
   \nonumber
\end{align}
so that the single $A_1$ mode comes from $X_z$ in CA but from the $W$ star in
CH. The folding of the parent phonons and the symmetries of the resulting
modes can be explored interactively in Sec.~1 of the interactive viewer of the
Supplemental Material~\cite{InteractiveSM}. Adding the $\Gamma$ contribution and removing the acoustic $B_2+E$ yields
the optical decompositions
\begin{align}
\Gamma_{\mathrm{opt}}^{\mathrm{CA}}&=A_1+2B_2+3E,
   \label{eq:CAopt}\\
\Gamma_{\mathrm{opt}}^{\mathrm{CH}}&=A_1+2A_2+3B_1+3B_2+6E,
   \label{eq:CHopt}
\end{align}
in agreement with previous
results~\cite{AlvarezGarcia2005,Lazewski2003,Derollez1999}. The single
totally symmetric mode of each phase is an anion ``breathing'' vibration in
which the cations remain at rest~\cite{AlvarezGarcia2005}; the two phases
differ only in the polarization pattern of that anion motion:
\begin{itemize}
\item In the \emph{CA} phase the two anions of the primitive cell displace
along the tetragonal $c$ ($z$) axis in antiphase. This pattern is the
$X_z$-folded ZB branch (anion motion $\parallel[001]$). It is the
Raman-active $A_1$ of CA.
\item In the \emph{CH} phase the four anions displace within the basal plane,
two along $[100]$ and two along $[010]$, antiparallel in pairs. This pattern
is the $W$-folded ZB branch and is the Raman-active $A_1$ of CH (the
$[W1]$ assignment of Ref.~\cite{AlvarezGarcia2005}, Table~I).
\end{itemize}
The $X_z$-derived anion-$z$ motion also exists in the CH cell, but there it
maps onto a Raman-\emph{silent} $A_2$ mode, at 191~cm$^{-1}$ in our HSE06
calculation for CuInSe$_2$ (the silent $[X1]$ mode of Table~I of
Ref.~\cite{AlvarezGarcia2005}, at 182~cm$^{-1}$ in their valence-force-field
model);
in the CA phase, where Cu and In layers alternate along $[001]$, the same
motion is totally symmetric and therefore Raman active. Thus the same ZB $X_z$ phonon is
silent in CH and Raman active in CA, while the ZB $W$ phonon supplies the
Raman-active CH $A_1$. This is the group-theoretical content of the observed
doublet.

\subsection{Consequence for the CA--CH frequency difference}
\label{sec:tenshift}

Because the CA and CH Raman $A_1$ modes descend from \emph{different} points
of the ZB Brillouin zone, $X_z$ and $W$, their frequency difference is, to
leading order, the difference between the anion-only phonons of the parent at
these two points. At $X$, the longitudinal modes of a ZB crystal involve one
sublattice each: the heavier atom moves in the LA mode and the lighter atom in
the LO mode. The anion-only $X_z$ mode is therefore the LA($X$) mode in ZnSe,
where Se is heavier than Zn, but the LO($X$) mode in ZnS, where S is lighter
than Zn. Since the cations are at rest in both $A_1$ modes, the Cu and In
masses do not enter their frequencies; the cation substitution acts only through
the force constants.

\begin{figure*}[tbp]
\includegraphics[width=0.85\textwidth]{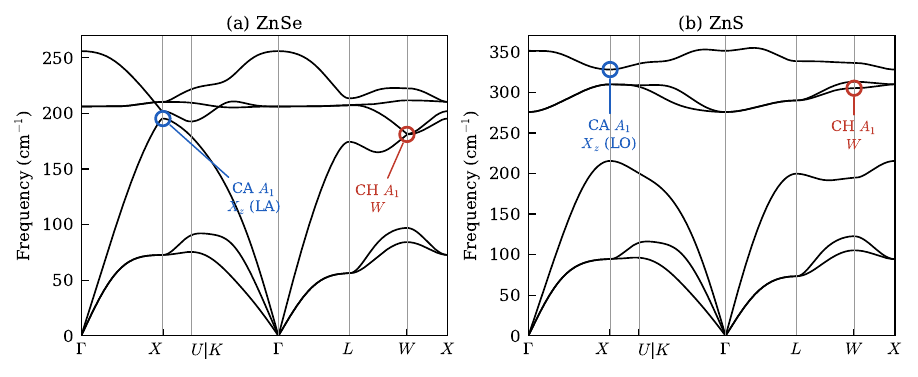}
\caption{\label{fig:dispzb}
HSE06 phonon dispersions of (a) ZnSe and (b) ZnS along the standard path of
the fcc Brillouin zone (Fig.~\ref{fig:bz}). Circles: the anion-only modes
at $X_z$ (blue) and $W$ (red), which become the totally symmetric $A_1$ Raman
modes of the CA and CH orderings, respectively (Sec.~\ref{sec:origin}). The $X_z$ mode is
LA($X$) in ZnSe and LO($X$) in ZnS. The LO--TO splitting at $\Gamma$ uses the
experimental $\varepsilon_\infty$ (Appendix~\ref{app:comp}). 
An interactive version of this figure is provided in Sec.~1 of the interactive viewer of the Supplemental Material~\cite{InteractiveSM}: the frequencies can be read off with the pointer, and clicking on any point of a branch shows an animation of the corresponding phonon mode.
}
\end{figure*}

Figure~\ref{fig:dispzb} shows the HSE06 phonon dispersions of ZnSe and ZnS
with the two anion-only modes marked. In ZnSe the $X_z$ mode, on the LA
branch, lies at 195.4~cm$^{-1}$ and the $W$ mode at 181.1~cm$^{-1}$; in ZnS
the $X_z$ mode is the top of the LO branch at 327.9~cm$^{-1}$, and the $W$
mode lies at 305.1~cm$^{-1}$. In both parents the $X_z$ mode is the higher
one, which fixes the order of the CA and CH $A_1$ lines, and the separation is
larger in ZnS, where the anion-only $X_z$ mode belongs to the optical branch. The HSE06
calculations of Sec.~\ref{sec:origin} confirm this picture quantitatively for
both compounds.

\subsection{Switching on the order: from the parent to the ternary compound}
\label{sec:protocol}

Zone folding tells which parent phonons arrive at $\Gamma$, but not how they
become visible. In ZnSe or ZnS computed in the CA or CH cell, the folded
zone-boundary modes have no Raman intensity at all: all atoms of a sublattice
are equivalent, and a mode whose displacements change sign between
equivalent atoms does not modulate the polarizability. The intensity of the
$A_1$ lines that dominate the measured spectra must therefore be created
entirely by the cation substitution. But by which of its ingredients: the
different masses of Cu and In, their different bonds, or their different
contributions to the electronic polarizability?

To answer this question, we turn the parent continuously into the ternary
compound. The masses, the force constants and the atomic Raman tensors
$\partial\chi/\partial u_\kappa$ (the change of the susceptibility $\chi$ with
the displacement of atom $\kappa$)~\cite{OLeary2024} are
interpolated linearly and independently between the parent (0) and the
ternary compound (1). At each stage the interpolated dynamical matrix is
diagonalized and the Raman spectrum is computed from the interpolated
tensors, exactly as for the end points, which are reproduced. The intermediate stages are not physical compounds: the interpolation is a diagnostic tool that separates the contributions of the three ingredients. 
Each mode is
traced back to the parent by projecting its mass-weighted eigenvector onto
the eigenvectors of the parent computed in the same cell, and the wave
vector of each parent mode ($\Gamma$, $X_z$ or the $W$ star) is identified
by Fourier-transforming its displacements over the equivalent atoms of each
sublattice.
One can thus follow how a silent zone-boundary phonon
of ZnSe lights up and becomes the strongest line of CuInSe$_2$
(Sec.~\ref{sec:ingredients}). The scheme is implemented in Sec.~2 (Zone
Folding) of the interactive viewer of the Supplemental
Material~\cite{InteractiveSM}, where the three ingredients can be switched
on with sliders, separately or together, and the modes and the spectrum
follow in real time.

The phonons, Raman tensors and Born effective charges were computed with the
HSE06 hybrid functional in {\sc fhi-aims}. The computational details and the
equations for the Raman spectra of oriented and polycrystalline samples are
given in Appendix~\ref{app:comp}, the band structures, which show the finite
gaps needed for meaningful dielectric and Raman tensors, in
Appendix~\ref{app:bands}, and the phonon dispersions in
Appendix~\ref{app:disp}.

\begin{table*}[tbp]
\caption{\label{tab:CHmodes}
Zone-center optical modes of CH CuInSe$_2$ and CuInS$_2$ (HSE06, in
cm$^{-1}$) compared with experiment. For CuInSe$_2$, the experimental values
are room-temperature TO frequencies from
infrared~\cite{Neumann1983IR,Neumann1986IR} and Raman measurements and from
inelastic neutron scattering~\cite{Derollez1999}, as compiled in Table~II of
Ref.~\cite{Lazewski2003}, and the $A_1$ frequency of
Ref.~\cite{AlvarezGarcia2005}; for CuInS$_2$, they are the TO frequencies
compiled in Table~I of Ref.~\cite{AlvarezGarcia2005}. Calculated and
measured modes are matched within each irreducible representation by
frequency order.
For each compound, the columns ``Parent'' and
``Origin'' give the mode of the parent (ZnSe or ZnS), computed in the same
cell, onto which the eigenvector projects most strongly, the zinc-blende
wave vector it belongs to ($W$ stands for the star
$\{W,W'\}$ of Eq.~\eqref{eq:CHfold}); the column ``Weight'' gives the
weight of this projection in \%. Projections are taken onto the full degenerate level
of the parent and, for the doubly degenerate $E$ modes, averaged over the two
partners. The $A_1$ weight of 100\% is exact by symmetry (see text);
weights near 50\% mark modes that mix parent modes of different wave
vectors.}
\begin{ruledtabular}
\begin{tabular}{l rrrrr rrrrr}
 & \multicolumn{5}{c}{CuInSe$_2$} & \multicolumn{5}{c}{CuInS$_2$} \\
\cline{2-6}\cline{7-11}
Mode & HSE06 & Exp. & Parent & Origin & Weight & HSE06 & Exp. & Parent & Origin & Weight \\
\colrule
$A_1$ & 173.4 & 173 & 181.1 & $W$ & 100 & 291.7 & 290 & 305.1 & $W$ & 100 \\
$A_2$ & 190.9 & 197\footnotemark[1] & 195.3 & $X_z$ & 74 & 327.9 & silent & 328.1 & $X_z$ & 66 \\
$A_2$ & 165.9 & 161\footnotemark[1] & 181.1 & $W$ & 74 & 268.8 & silent & 305.1 & $W$ & 66 \\
$B_1$ & 213.8 & 207\footnotemark[1] & 222.7 & $W$ & 91 & 323.7 & --- & 336.3 & $W$ & 97 \\
$B_1$ & 151.2 & 159\footnotemark[1] & 202.0 & $X_z$ & 91 & 159.2 & 157 & 215.5 & $X_z$ & 95 \\
$B_1$ & 78.0 & 62\footnotemark[1] & 84.3 & $W$ & 100 & 90.8 & --- & 105.3 & $W$ & 98 \\
$B_2$ & 211.0 & 213 & 222.7 & $W$ & 83 & 325.0 & 321 & 336.3 & $W$ & 84 \\
$B_2$ & 174.5 & 179 & 206.2 & $\Gamma$ & 84 & 230.0 & 234 & 275.7 & $\Gamma$ & 84 \\
$B_2$ & 66.3 & 64 & 84.3 & $W$ & 99 & 79.5 & 79 & 105.3 & $W$ & 98 \\
$E$   & 210.2 & 213 & 210.3 & $X_z$ & 54 & 321.5 & 323 & 313.1 & $W$ & 53 \\
$E$   & 203.9 & 206 & 206.2 & $\Gamma$ & 48 & 292.7 & 295 & 309.8 & $X_z$ & 38 \\
$E$   & 173.7 & 178 & 206.2 & $\Gamma$ & 42 & 237.8 & 244 & 275.7 & $\Gamma$ & 57 \\
$E$   & 132.8 & 137\footnotemark[1] & 181.5 & $W$ & 84 & 137.1 & 140 & 194.4 & $W$ & 92 \\
$E$   & 75.1 & 77 & 97.0 & $W$ & 84 & 90.3 & 88 & 122.7 & $W$ & 82 \\
$E$   & 57.2 & 58 & 72.7 & $X_z$ & 85 & 71.2 & 67 & 94.5 & $X_z$ & 84 \\
\end{tabular}
\end{ruledtabular}
\footnotetext[1]{Inelastic neutron scattering~\cite{Derollez1999}; these
modes are not observed in the infrared or room-temperature Raman spectra.}
\end{table*}

\section{Results}
\label{sec:results}

\subsection{Zone-center phonons}
\label{sec:gamma}

Tables~\ref{tab:CHmodes} and \ref{tab:CAmodes} list the zone-center optical
modes of both compounds in both orderings. The mode counts agree with
Eqs.~\eqref{eq:CAopt} and \eqref{eq:CHopt}. 
For CH CuInS$_2$ the HSE06
frequencies agree with the Raman and infrared data compiled in
Ref.~\cite{AlvarezGarcia2005} to within 3\% for all observed modes above
80~cm$^{-1}$ and within about 4~cm$^{-1}$ for the lowest $E$ mode, including
the $A_1$ mode (291.7 vs.\ 290~cm$^{-1}$). For CH
CuInSe$_2$ the $A_1$ mode agrees equally well (173.4 vs.\
173--175~cm$^{-1}$~\cite{AlvarezGarcia2005,Yang2006,Guc2022}). The reported
frequencies of the weaker modes scatter between experiments; we use the
infrared~\cite{Neumann1983IR,Neumann1986IR}, Raman and neutron
data~\cite{Derollez1999} compiled and critically discussed in
Ref.~\cite{Lazewski2003} (Table~\ref{tab:CHmodes}). All modes agree with these
data to within 5\%, except the lowest $B_1$ mode (78.0 vs.\ 62~cm$^{-1}$).
In the CA phase only the $A_1$ mode has been identified unambiguously; the
HSE06 frequencies, 185.4 (CuInSe$_2$) and 309.9~cm$^{-1}$ (CuInS$_2$), lie
2--5~cm$^{-1}$ above the measured 183 and
305~cm$^{-1}$~\cite{AlvarezGarcia2005}. Earlier calculations placed the CA
$A_1$ mode of CuInSe$_2$ at 189~cm$^{-1}$ (LDA frozen
phonon~\cite{AlvarezGarcia2005}) and 190~cm$^{-1}$ (GGA finite
displacement~\cite{Lazewski2003}), and the valence force field of
Ref.~\cite{AlvarezGarcia2005} at 171~cm$^{-1}$, or 182~cm$^{-1}$ after
rescaling with the measured CH $A_1$ frequency. The weaker CA bands are
discussed in Sec.~\ref{sec:raman}.
The
full phonon dispersions are shown in Appendix~\ref{app:disp}.

\begin{table}[tbp]
\caption{\label{tab:CAmodes}
Zone-center optical modes of CA CuInSe$_2$ and CuInS$_2$ (HSE06, in
cm$^{-1}$), with the parent mode, its zinc-blende wave vector and the weight
of the projection (\%) as in Table~\ref{tab:CHmodes}. Experimental $A_1$
frequencies from Ref.~\cite{AlvarezGarcia2005}; the other CA modes have not
been identified experimentally.}
\begin{ruledtabular}
\begin{tabular}{l rrrcr}
Mode & HSE06 & Exp. & Parent & Origin & Weight \\
\colrule
\multicolumn{6}{l}{CuInSe$_2$ (parent ZnSe)} \\
$A_1$ & 185.4 & 183 & 195.4 & $X_z$ & 100 \\
$B_2$ & 214.2 & --- & 206.2 & $\Gamma$ & 70 \\
$B_2$ & 131.3 & --- & 202.1 & $X_z$ & 71 \\
$E$ & 201.5 & --- & 210.2 & $X_z$ & 75 \\
$E$ & 173.5 & --- & 206.2 & $\Gamma$ & 75 \\
$E$ & 54.0 & --- & 72.6 & $X_z$ & 99 \\
\colrule
\multicolumn{6}{l}{CuInS$_2$ (parent ZnS)} \\
$A_1$ & 309.9 & 305 & 327.9 & $X_z$ & 100 \\
$B_2$ & 288.3 & --- & 275.5 & $\Gamma$ & 85 \\
$B_2$ & 135.1 & --- & 215.4 & $X_z$ & 84 \\
$E$ & 308.1 & --- & 309.4 & $X_z$ & 77 \\
$E$ & 224.9 & --- & 275.5 & $\Gamma$ & 77 \\
$E$ & 67.9 & --- & 94.3 & $X_z$ & 98 \\
\end{tabular}
\end{ruledtabular}
\end{table}

\begin{figure}[tbp]
\includegraphics[width=\columnwidth]{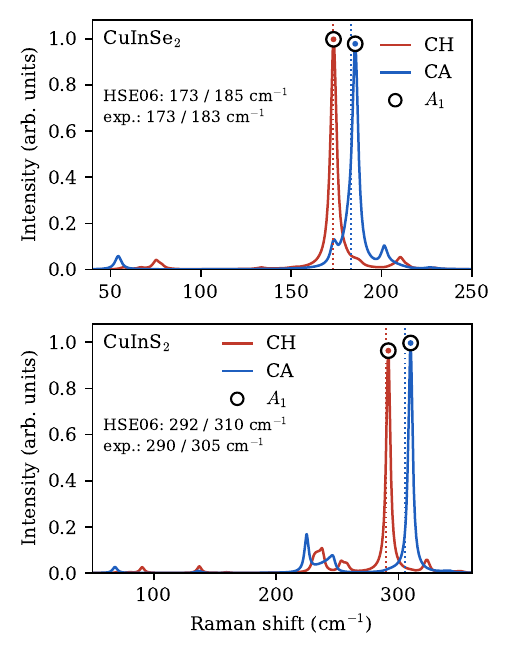}
\caption{\label{fig:raman}
HSE06 Raman spectra of polycrystalline CH (red) and CA (blue) CuInSe$_2$
(top) and CuInS$_2$ (bottom): average over the direction of the phonon wave
vector including the long-range field, so that the polar modes contribute TO,
LO and mixed TO--LO modes (Appendix~\ref{app:comp}), with the
thermal factor at 300~K and Lorentzian broadening of 4~cm$^{-1}$, per atom,
with CH and CA on a common scale normalized to the stronger of the two $A_1$
lines. Circles: the
zone-folded, anion-only $A_1$ modes marked at $\Gamma$ in
Fig.~\ref{fig:dispcells} (zone-folded $W$ mode in CH, $X_z$ mode in CA).
Dotted lines: measured CH and CA $A_1$ frequencies~\cite{AlvarezGarcia2005}.
The transition from the spectra of the parents to these spectra can be
followed in Sec.~2 (Zone Folding) of the interactive viewer of the
Supplemental Material~\cite{InteractiveSM}.}
\end{figure}

\begin{figure*}[tbp]
\includegraphics[width=0.82\textwidth]{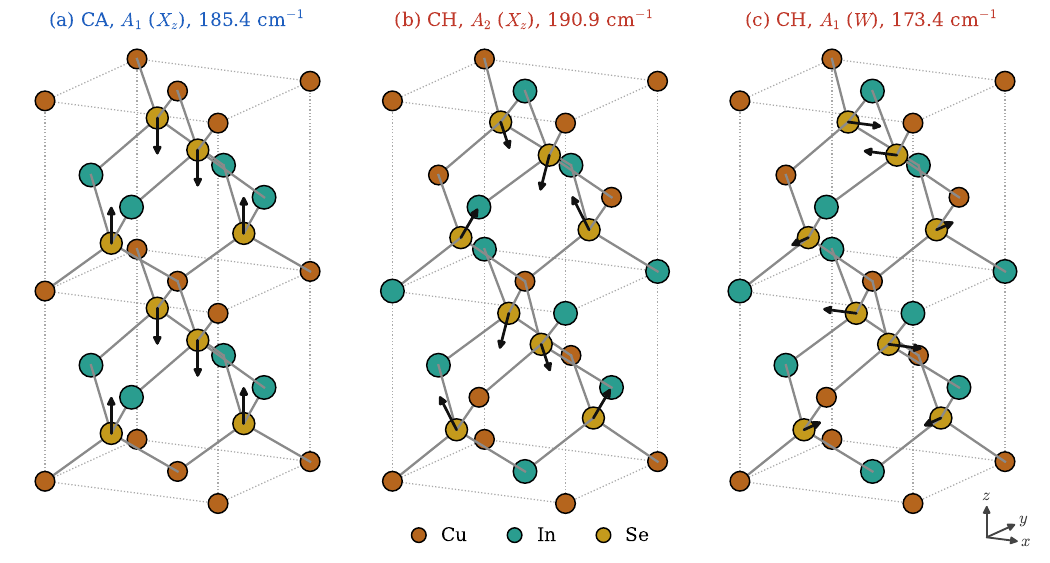}
\caption{\label{fig:xwmodes}
Anion-only modes of CuInSe$_2$ (HSE06 eigenvectors) in the
$a_0\times a_0\times 2a_0$ block of Fig.~\ref{fig:realspace}: (a) the $A_1$
mode of CA, identical to the $X_z$ anion mode of ZnSe; (b) the silent $A_2$
mode of CH derived from $X_z$; (c) the $A_1$ mode of CH, identical to a
combination of the degenerate $W$ anion modes of ZnSe. Arrows are drawn on a
common scale; positions without the tetragonal distortion.}
\end{figure*}

\subsection{Raman spectra}
\label{sec:raman}

The calculated Raman spectra of polycrystalline samples are shown in
Fig.~\ref{fig:raman}, on a common per-atom scale for the two orderings of each
compound. All four spectra are dominated by the $A_1$ mode, in agreement with
experiment~\cite{Tanino1992,AlvarezGarcia2005}. The CA $A_1$ line lies
12.0~cm$^{-1}$ (CuInSe$_2$) and 18.2~cm$^{-1}$ (CuInS$_2$) above the CH $A_1$
line, compared with the measured 10 and 15~cm$^{-1}$~\cite{AlvarezGarcia2005},
and it is about as intense as the CH $A_1$ line. A small CA volume
fraction therefore produces the high-frequency shoulder or satellite seen in
the experiments, with an intensity proportional to that fraction, as
observed~\cite{AlvarezGarcia2005}. The next strongest CA features are $E$
modes, at 201.5 and 173.5~cm$^{-1}$ in CuInSe$_2$ and at 224.9~cm$^{-1}$ in
CuInS$_2$; the CuInSe$_2$ mode at 173.5~cm$^{-1}$ coincides with the CH $A_1$
line and is therefore hidden in mixed-phase samples. These $E$ modes are
polar: in the powder spectra, part of their intensity is carried by LO and
mixed TO--LO modes at higher frequency, which appear as weak shoulders and
bands above the TO lines in Fig.~\ref{fig:raman}.

With the Born effective charges of the HSE06 calculations and the
$\varepsilon_\infty$ of Appendix~\ref{app:comp}, the polar CA modes of CuInSe$_2$ have
TO/LO frequencies of 54.0/54.7, 173.5/182.3 and 201.5/225.9~cm$^{-1}$ ($E$,
phonon wave vector perpendicular to $c$) and 131.3/135.4 and
214.2/233.4~cm$^{-1}$ ($B_2$, wave vector along $c$). The LO component of the middle $E$ mode, at
182.3~cm$^{-1}$, lies only 3.1~cm$^{-1}$ below the CA $A_1$ line. In
backscattering from a $(001)$ face it is forbidden in all polarizations,
whereas the $A_1$ line is allowed in parallel polarization; on the $(112)$
face its mixed TO--LO counterpart, at 180.0~cm$^{-1}$, reaches about a fifth
of the intensity of the CA $A_1$ line. The band at 183--185~cm$^{-1}$ is
therefore dominated by the $A_1$ line, in agreement with its
polarization~\cite{AlvarezGarcia2005,Stanbery2002}.
\L{}a\.zewski \textit{et al.}~\cite{Lazewski2003} instead assigned this band to
the LO component of the middle $E$ mode, enhanced by resonance, and the CA $A_1$
mode to a weak band at 195~cm$^{-1}$. Our calculated $A_1$ frequency of
185.4~cm$^{-1}$ agrees with the strong band, but not with the weak one.
Moreover, the strong band remains totally symmetric away from
resonance~\cite{AlvarezGarcia2005}, which rules out a resonantly enhanced $E$
mode as its main origin. The other CA modes are very weak
or overlap with CH modes and are therefore less suited to identify CA domains.
In CuInS$_2$ the CA $E$ mode closest to the $A_1$ line
lies at 308.1~cm$^{-1}$, only 1.8~cm$^{-1}$ below the $A_1$ line, with about
a tenth of its intensity when all polar modes are placed at their TO
frequencies; its LO component is at
342.8~cm$^{-1}$, and the $B_2$ modes have TO/LO frequencies of 135.1/138.3
and 288.3/325.5~cm$^{-1}$.

On oriented samples the two $A_1$ lines can also be told apart by their
polarization.
Their Raman tensors have the form $\mathrm{diag}(a,a,b)$ with
$b/a=0.71$ in CH and 1.42 in CA for CuInSe$_2$ (0.73 and 1.60 for
CuInS$_2$), so that the CA line is strongest for light polarized along the
$c$ axis and the CH line for light polarized perpendicular to it. This
difference reflects the direction of the anion displacements, as explained
in Sec.~\ref{sec:ingredients}.
Table~\ref{tab:geometry} gives the $A_1$ intensities
for standard backscattering geometries, assuming that the $c$ axes of the CA
domains are parallel to that of the CH matrix, as found in epitaxial
layers~\cite{AlvarezGarcia2005}. The intensity ratio of the CA and CH lines
changes by a factor of 4 (CuInSe$_2$) to 5 (CuInS$_2$) between the
geometries $x(zz)\bar x$ and $z(xx)\bar z$. On the $(112)$ face of CH, the
usual growth face of films, it changes by a factor of 2.5 to 3 when the
polarization is rotated in the face from the direction perpendicular to $c$
to the one inclined to it. For crossed polarizations along these axes both $A_1$ lines vanish.
Rotating the polarization by $45^\circ$ in the $(001)$ face, from
$z(xx)\bar z$ to $z(x'x')\bar z$ with $x'=[110]$, leaves the $A_1$
intensities unchanged but replaces the weak $B_1$ lines by the $B_2$(LO)
lines. 

The full spectra, including the $B_1$, $B_2$ and $E$ lines, can be explored
for any direction and polarization of the light in Sec.~3 (Raman Spectra of
Oriented Samples) of the interactive viewer (Supplemental
Material~\cite{InteractiveSM}), where each mode can also be animated. In
particular, the viewer shows how the polar $B_2$ and $E$ modes mix and shift
between their TO and LO frequencies as the phonon wave vector is tilted away
from the $c$ axis.

\begin{table}[tbp]
\caption{\label{tab:geometry}
Intensity of the CH and CA $A_1$ lines for backscattering on oriented
samples (HSE06, thermal factor at 300~K), per formula unit and in units of
the orientation-averaged CH line of the same compound. $x$, $y$, $z$ are the
cubic axes of the parent, with $z$ along the common $c$ axis of CH and CA;
the $(112)$ face of CH is the $(111)$ face of the parent, and
$\mathbf{e}$ is the polarization of the incident and scattered light.
$x(yy)\bar x$ and $z(x'x')\bar z$, with $x'=[110]$, give the same values as $z(xx)\bar z$. In crossed
polarization, $z(xy)\bar z$, $x(yz)\bar x$ and crossed on $(112)$, both
lines vanish.}
\begin{ruledtabular}
\setlength{\tabcolsep}{3.5pt}
\begin{tabular}{l ccc ccc}
 & \multicolumn{3}{c}{CuInSe$_2$} & \multicolumn{3}{c}{CuInS$_2$} \\
\cline{2-4}\cline{5-7}
Geometry & CH & CA & CA/CH & CH & CA & CA/CH \\
\colrule
Powder & 1.00 & 1.04 & 1.04 & 1.00 & 1.01 & 1.01 \\
$z(xx)\bar z$ & 1.21 & 0.78 & 0.65 & 1.19 & 0.67 & 0.56 \\
$x(zz)\bar x$ & 0.60 & 1.57 & 2.61 & 0.63 & 1.72 & 2.73 \\
$(112)$, $\mathbf{e}\,\|\,[1\bar10]$ & 1.21 & 0.78 & 0.65 & 1.19 & 0.67 & 0.56 \\
$(112)$, $\mathbf{e}\,\|\,[11\bar2]$ & 0.78 & 1.28 & 1.64 & 0.80 & 1.32 & 1.65 \\
\end{tabular}
\end{ruledtabular}
\end{table}

\begin{figure}[tbp]
\includegraphics[width=\columnwidth]{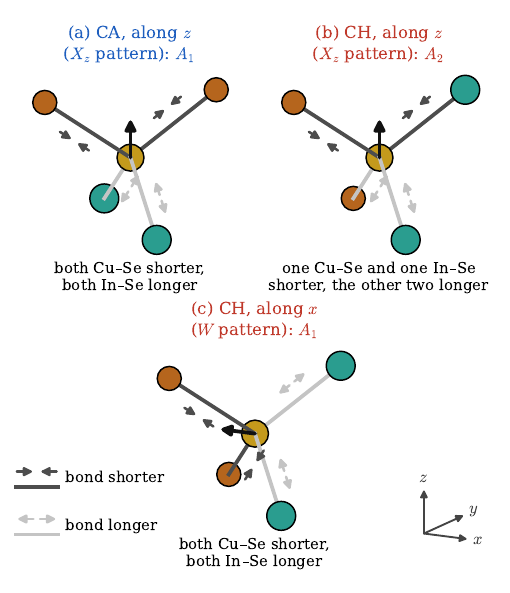}
\caption{\label{fig:xwbonds}
Anion tetrahedron with two Cu and two In neighbors, and the first-order change
of the four bond lengths (arrowheads beside each bond pointing toward each
other and dark gray bond: shorter; pointing apart and light gray bond: longer) when the anion moves
along the arrow. (a) CA, displacement along $z$ (the $X_z$ pattern; $A_1$).
(b) CH, the same displacement along $z$ ($A_2$, silent): one Cu--anion and
one In--anion bond become shorter, the other two longer. (c) CH,
displacement along $x$ toward the Cu pair (the $W$ pattern; $A_1$). Colors
as in Fig.~\ref{fig:realspace}.}
\end{figure}

\subsection{Parent origin of the \texorpdfstring{$A_1$}{A1} modes}
\label{sec:origin}

Since ZnSe and ZnS were computed in the same cells as the ternary
compounds, each mode of the ternary compound can be expanded in the modes of
its parent (Tables~\ref{tab:CHmodes} and \ref{tab:CAmodes}). Both $A_1$
modes project to 100\% onto a single anion-only parent mode
(Fig.~\ref{fig:xwmodes}): the CA $A_1$ mode onto the $X_z$ mode [LA($X$) at
195.4~cm$^{-1}$ in ZnSe, LO($X$) at 327.9~cm$^{-1}$ in ZnS], and the CH
$A_1$ mode onto the doubly degenerate anion mode of the $W$ star (181.1 and
305.1~cm$^{-1}$). This is exact by symmetry: $A_1$ occurs only once in the
space of atomic displacements of either cell, because the cations sit on
sites of $S_4$ (CH) and $D_{2d}$ (CA) symmetry and cannot move in an $A_1$ mode. The $A_1$
eigenvector is therefore fixed by the space group, which the parent computed
in the same cell shares; the ordering and the tetragonal distortion change
only its frequency. Modes of the other irreducible representations, which
occur several times, mix parent modes of different wave vectors: the silent
CH $A_2$ mode derived from $X_z$ [Fig.~\ref{fig:xwmodes}(b)] contains 26\%
(CuInSe$_2$) or 34\% (CuInS$_2$) of the $W$ anion mode of the same symmetry.

Why the same anion motion along $z$ is Raman active in CA but silent in CH
follows from the two Cu and two In neighbors of each anion
(Fig.~\ref{fig:xwbonds}). In CA both Cu neighbors lie on one side along
$z$, so the $X_z$ displacement shortens both Cu--anion bonds and lengthens
both In--anion bonds. In CH one Cu and one In neighbor lie above the anion
and one of each below, so the same displacement does not distinguish Cu from
In; here the Cu pair lies along $x$ or $y$, and the displacement toward it is
the $W$ pattern. In both structures the $A_1$ mode is thus the motion of each
anion toward its two Cu neighbors, and the direction of this motion selects
the parent wave vector. Since the atomic Raman tensors of the anions in the ternary compound
differ from those of the parent through this Cu/In inequivalence
(Sec.~\ref{sec:ingredients}), only modes that change the Cu and In bonds
differently couple to light.

The frequency difference of the two $A_1$ lines is therefore inherited from
the parent (Sec.~\ref{sec:tenshift}). The cation substitution lowers the two
anion modes by 10.0 (CA) and 7.7~cm$^{-1}$ (CH) in CuInSe$_2$, and by 18.0
and 13.4~cm$^{-1}$ in CuInS$_2$, through the force constants alone, since
the cations do not move. The parent separations of 14.3 and 22.8~cm$^{-1}$
thus become 12.0 and 18.2~cm$^{-1}$, against 10 and 15~cm$^{-1}$
measured~\cite{AlvarezGarcia2005}.
By contrast, the largest shifts in Tables~\ref{tab:CHmodes}
and~\ref{tab:CAmodes} occur for the modes derived from
cation-only parent phonons: in CuInSe$_2$, the $E$ mode at
132.8~cm$^{-1}$ (from $W$) and the $B_1$ mode at
151.2~cm$^{-1}$ (from $X_z$) in CH, and the $B_2$ mode at
131.3~cm$^{-1}$ (from $X_z$) in CA, which lie 49--71~cm$^{-1}$
below their parent modes (56--80~cm$^{-1}$ in CuInS$_2$).
Their frequencies, unlike those of the $A_1$ modes, are lowered
by the heavier In mass as well as by the change in the force
constants.

\subsection{Why the folded modes are Raman active}
\label{sec:ingredients}

As anticipated in Sec.~\ref{sec:protocol}, the folded modes of ZnSe have
no Raman intensity: in the CH and CA cells, 100\% of the Raman weight is in
the zone-center TO mode at 206.2~cm$^{-1}$. We now switch on the masses,
the force constants and the Raman tensors of CuInSe$_2$ one at a time.
Changing the masses or the force constants alone redistributes part of the
TO intensity onto folded modes but changes the total Raman intensity by at most
20\% (25\% in the sulfides). Changing only the Raman tensors increases the total intensity by a
factor of about 800 and puts more than 95\% of it into folded modes. Already
at this stage, with the masses and force constants of ZnSe, the strongest
line is the parent mode of the $A_1$ line (Sec.~\ref{sec:origin}), and the
force constants of CuInSe$_2$ then shift it to its final position. The
sulfides behave in the same way (a factor of about 220, 94--95\% in folded
modes), with two differences: the enhancement is four times smaller, and the
masses alone move only 6--9\% of the weight into folded modes, against
46--53\% in the selenides, consistent with the smaller share of the cations
in the kinetic energy of the parent TO mode (33\% in ZnS, 55\% in ZnSe).

These are the end points of a continuous interpolation, which can be
followed with sliders in Sec.~2 (Zone Folding) of the interactive viewer
(Supplemental Material~\cite{InteractiveSM}). With the Raman-tensor slider
alone, the folded $W$ (CH) or $X_z$ (CA) anion mode appears at the frequency
of the parent and grows until it dominates the spectrum; the force-constant
slider then moves it to its final position, while the masses mainly
redistribute the weight of the TO line among modes of similar frequency.

Switching on the atomic Raman tensors of only one species shows that the effect
comes from the anions: the Se tensors alone give 859 (CH) and 1067 (CA) times
the ZnSe intensity, the cation tensors only 63 and 200 (231 and 250 against
13 and 25 for the sulfides). In CuInSe$_2$ the Se tensors are both much
larger, consistent with the smaller gap, and no longer the same for all
anions, since each anion now has two Cu and two In neighbors in a specific
spatial arrangement. A displacement of an anion toward its Cu pair, which
shortens both Cu--anion bonds and lengthens both In--anion bonds
(Fig.~\ref{fig:xwbonds}), gives a diagonal atomic Raman tensor
$\Omega\,\partial\chi/\partial u$ ($\Omega$: cell volume) about 50 times
larger than the $T_d$ component of ZnSe ($-0.8$~\AA$^2$), largest along the
displacement (43~\AA$^2$ against 25--31~\AA$^2$ perpendicular to it). Summed
over the anions of the $A_1$ mode, this gives $\mathrm{diag}(a,a,b)$ with
$b>a$ in CA, where the anions move along $z$, and $b<a$ in CH, where they
move in the basal plane (Sec.~\ref{sec:raman}).

\section{Conclusions}
\label{sec:concl}

The 10--15~cm$^{-1}$ frequency difference between the totally symmetric Raman modes of
CuAu-ordered and chalcopyrite CuInSe$_2$ and CuInS$_2$, used to detect CuAu
domains in chalcopyrite films~\cite{AlvarezGarcia2005}, is inherited from
the phonon dispersion of the zinc-blende parents ZnSe and ZnS. Zone folding
maps the parent point $X_z$ onto $\Gamma$ of both ordered cells and the $W$
points onto $\Gamma$ of the CH cell only, and the zone center of the parent
contributes no $A_1$ mode. The dominant $A_1$ modes of both CH and CA are therefore folded
zone-boundary phonons in which only the anions move: the $X_z$ mode in CA and
the $W$ mode in CH.

HSE06 calculations of the ternary compounds and of their parents in
identical cells confirm this assignment quantitatively. They reproduce the
measured $A_1$ frequencies of both orderings in both compounds to within a
few cm$^{-1}$, and each $A_1$ mode projects 100\% onto its parent mode.
The order and approximate size of the CA--CH frequency difference are thus set by the parent: the
$X_z$ anion mode lies above the $W$ anion mode, by 14.3~cm$^{-1}$ in ZnSe,
where it is on the LA branch, and by 22.8~cm$^{-1}$ in ZnS, where the anion
is the lighter atom and the mode is on the LO branch. The cation substitution
lowers both modes by 8--18~cm$^{-1}$ without changing their order, leaving
differences of 12.0~cm$^{-1}$ in CuInSe$_2$ and 18.2~cm$^{-1}$ in CuInS$_2$,
compared with 10 and 15~cm$^{-1}$ measured. In both phases, the large Raman
intensity of the folded modes comes mainly from the change of the atomic
Raman tensors of the anions (compared to the parent compounds), not from the changed masses or force constants. The
interactive viewer provided with this paper (Supplemental Material~\cite{InteractiveSM})
lets the reader follow this transition from the spectra of the parents to
those of the ternary compounds continuously, one ingredient at a time.

Since the argument rests only on the common zinc-blende 
ancestry, our analysis of the Raman spectra of the CH and CA phases of
CuInSe$_2$ and CuInS$_2$ can be applied to a large class of ternary
semiconductors derived from either zinc-blende or wurtzite parent compounds,
e.g., the II--IV--V$_2$ phosphides ZnGeP$_2$ and
ZnSnP$_2$~\cite{Bettini1974,Mintairov1999} or the II--IV--N$_2$ nitrides such as
ZnGeN$_2$~\cite{Quayle2015,Blanton2017,Hagemann2016,Blanton2017b}.
Appendix~\ref{app:family} shows this for CuGaSe$_2$ and CuGaS$_2$.

\section*{Data availability}

The relaxed structures, dynamical matrices, force constants, dielectric
tensors, Born effective charges, atomic Raman tensors, phonon dispersions and
Raman spectra, as well as the Python scripts used to post-process the data, are
available at \url{https://github.com/ljwirtz/raman_chalc_cuau/tree/main/data}.

\begin{acknowledgments}
We thank P. Arnoud and P. Dale for fruitful discussions and for drawing
our attention to the Raman spectra of the CH and CA phases. We acknowledge
the use of the HPC facilities of the University of
Luxembourg~\cite{VCPKVO_HPCCT22}. S.K. and L.W. acknowledge funding by the
FNR through project FNR13310840-LIAM.
The Instituto de Microelectr\'onica de Barcelona (IMB-CNM, CSIC) has been
accredited as a Mar\'{\i}a de Maeztu Unit of Excellence, a distinction
awarded by the Spanish State Research Agency for the period 2024--2030
(Ref.~CEX2023-001397, funded by MICIU/AEI/\allowbreak 10.13039/501100011033).
We used the AI assistant Claude (Claude Opus 5.5, Anthropic) to draft parts of the manuscript text from outlines and results provided by the authors and to write the code of the interactive Supplemental Material. The authors directed this work, checked and revised all content, and assume full responsibility for the paper.
\end{acknowledgments}

\appendix

\section{Computational details}
\label{app:comp}

\begin{figure*}[tbp]
    \includegraphics[width=0.49\textwidth]{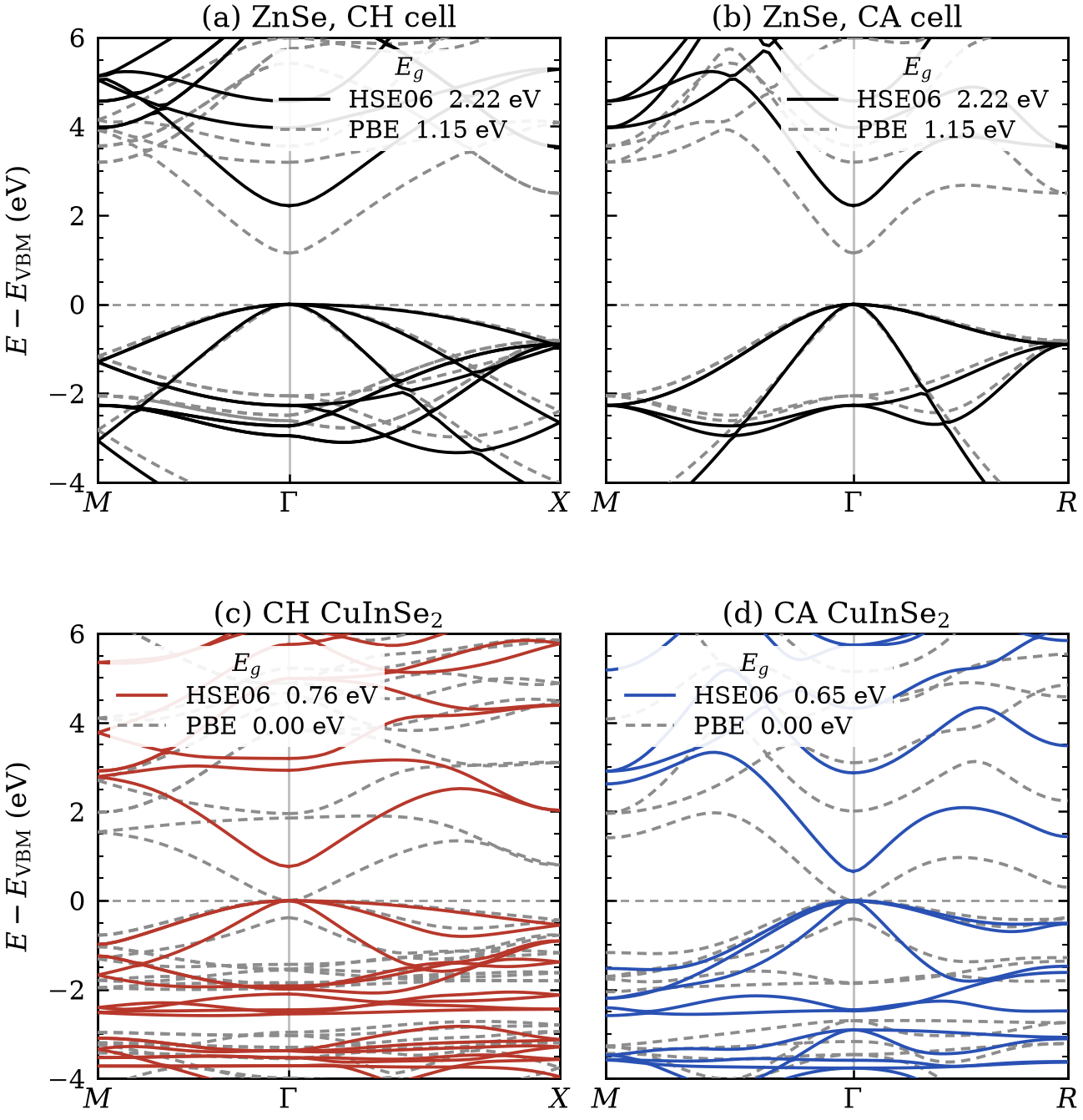}\hfill
    \includegraphics[width=0.49\textwidth]{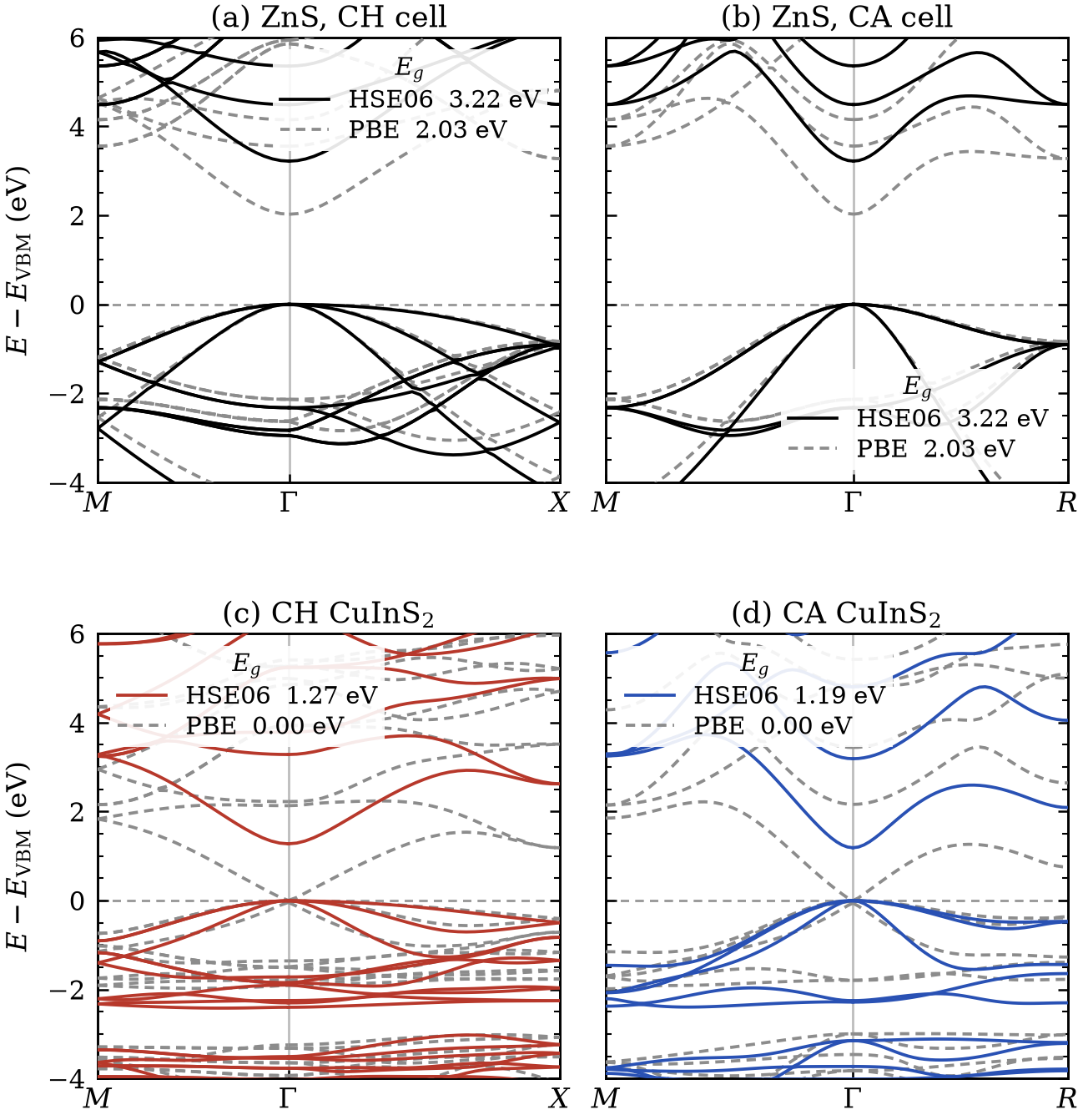}
    \caption{
    HSE06 band structures of the selenides (left) and sulfides (right).
    ZnSe and ZnS are shown for the CA and CH cells (top rows), while
    CuInSe$_2$ and CuInS$_2$ are shown for the CA and CH orderings
    (bottom rows). The band structures are plotted along
    M--$\Gamma$--R (CA) and M--$\Gamma$--X (CH).
    Energies are referenced to the valence-band maximum (VBM), and
    the PBE band structures are shown to illustrate the gap closure.
    }
    \label{fig:bands}
\end{figure*}

\begin{figure*}[tbp]
\includegraphics[width=\textwidth]{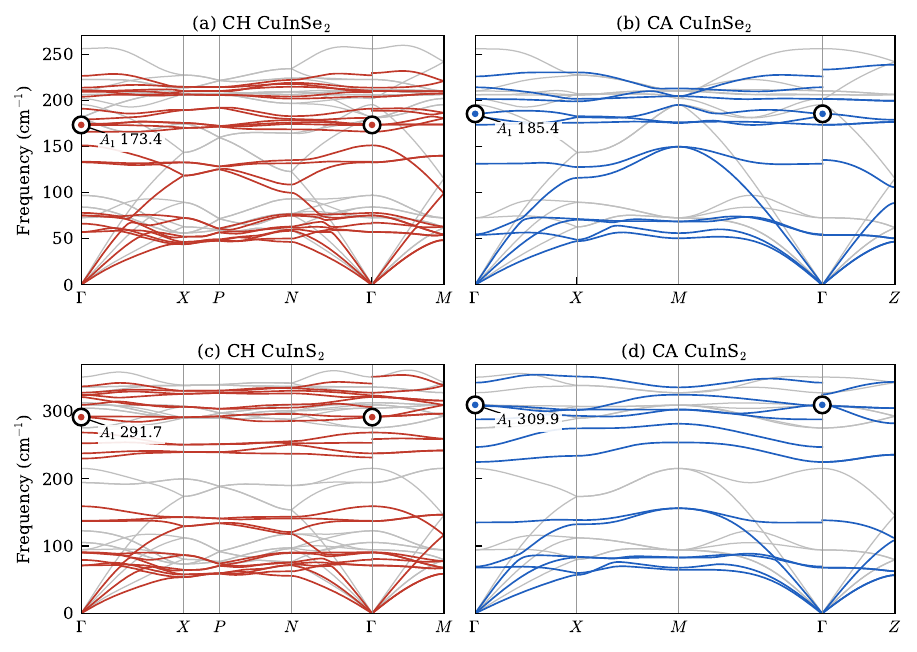}
\caption{\label{fig:dispcells}
HSE06 phonon dispersions of CH (a, c; red) and CA (b, d; blue) CuInSe$_2$ (top) and
CuInS$_2$ (bottom). Gray: ZnSe and ZnS computed in the same cells (folded
zinc-blende bands). Circles: the totally symmetric anion-only $A_1$ mode at
$\Gamma$, which dominates the Raman spectrum (Fig.~\ref{fig:raman}); it is the
zone-folded $W$ mode in CH and the zone-folded $X_z$ mode in CA
(Fig.~\ref{fig:dispzb}). The parent bands are drawn at the same labeled points of
the path; the slightly smaller lattice constant of the parent is not
rescaled. An interactive version of this figure, in which the parent and compound can also be shown in separate panels, is provided in Sec.~1 of the interactive viewer of the Supplemental Material~\cite{InteractiveSM}.}
\end{figure*}

For the \emph{ab initio} calculations at the level of density-functional theory (DFT), we used the all-electron
code {\sc fhi-aims}~\cite{Blum2009} with numeric atom-centered orbitals and the basis sets for ``intermediate'' precision. 
Semilocal functionals underestimate the band gap to the extent that valence and conduction band touch
each other in CuInSe$_2$~\cite{Vidal2010,Pohl2013}. This would make a meaningful calculation of the dielectric tensor, Raman tensor and effective charges impossible. 
Therefore, we use 
the HSE06 screened hybrid functional~\cite{Heyd2003,Krukau2006} (screening parameter
$\omega=0.20$~\AA$^{-1}$, 25\% exact exchange) which opens up the band gap
(see Appendix~\ref{app:bands} for the band structures).
The Brillouin zones of the CH (CA) cells were sampled with
$6\times 6\times 6$ ($8\times 8\times 6$) $\bm k$-point meshes.
The force threshold for the structural optimization was set to $10^{-3}$~eV/\AA.
Lattice parameters and internal coordinates of CuInSe$_2$ and CuInS$_2$ in
the CH and CA orderings and of ZnSe and ZnS were fully relaxed
(Table~\ref{tab:structures}).

Force constants were obtained with the finite-displacement method as
implemented in {\sc phonopy}~\cite{Parlinski1997,Togo2015,Togo2023}, using
64-atom supercells, a $\Gamma$-centered $2\times 2\times 2$ $\bm k$-point mesh and displacements of 0.01~\AA.
The parent compounds ZnSe and ZnS were computed both in their two-atom primitive cells and in the
four-atom CA and eight-atom CH cells, with the same orientation and the same
order of the atoms as the ternary compounds, so that the eigenvectors of
parent and ternary compound can be compared one to one. 
The atomic Raman tensors $\partial\chi_{\alpha\beta}/\partial u_{\kappa\gamma}$ were
calculated by finite differences of the high-frequency dielectric tensor $\varepsilon_\infty$ with atomic displacements of $\pm0.01$~\AA, the dielectric tensor being computed with HSE06 at each displaced geometry in the random phase approximation (RPA) with $18\times 18\times 18$, $12\times 12\times 12$ and $16\times 16\times 11$ $\bm k$-point meshes for the two-atom parent cells, the CH and the CA cells, respectively.
Born effective charges were obtained with HSE06 by finite differences of the
Berry-phase polarization with respect to atomic displacements~\cite{Carbogno2025},
using the \texttt{BEC.py} utility of {\sc fhi-aims}. The non-analytic term
is included for the polar $B_2$ and $E$ modes in all spectra and in the
dispersions; the $A_1$, $A_2$ and $B_1$ modes are not polar and are unaffected. For the
phonon dispersions, the force constants were interpolated with
\texttt{matdyn.x} of {\sc quantum espresso}~\cite{Giannozzi2009} along the
high-symmetry paths of Fig.~\ref{fig:bz}. The HSE06 high-frequency dielectric constants
obtained with {\sc fhi-aims} are 20--23\% below experiment for the parents
(4.60 for ZnSe, 3.93 for ZnS), which would overestimate the LO--TO
splitting. Therefore, we use the experimental values for the parents,
$\varepsilon_\infty=5.75$ (ZnSe) and 5.1 (ZnS)~\cite{Madelung2004}. 
For the ternary compounds, whose reported values scatter strongly, we scale
the HSE06 tensors by 1.3, the factor that brings the parents close to
experiment (1.25 for ZnSe, 1.30 for ZnS). This gives
$\varepsilon_\infty=8.04/7.81$ (CH) and 7.87/8.44 (CA) for CuInSe$_2$, and
6.47/6.33 (CH) and 6.24/6.63 (CA) for CuInS$_2$ ($\perp/\parallel c$). The
Born charges are those of HSE06. The atomic Raman tensors are used unscaled; a
common scale factor would not change the relative intensities within each
spectrum.
To leave the force
constants computed in the supercells unchanged, the short-range part of the
real-space force constants was corrected for the change of the dipole--dipole
term, so that the dynamical matrices on the commensurate $\bm q$ grid are
exactly those of the calculation; only the LO branches near $\Gamma$ change.
With this choice LO($\Gamma$) is 256~cm$^{-1}$ in ZnSe and 351~cm$^{-1}$ in
ZnS, compared with the measured 250 and 351~cm$^{-1}$ (at 80~K for ZnS)~\cite{Irwin1972,Cheng2009ZnS}.

The zone-center frequencies and eigenvectors were obtained from the dynamical
matrix after imposing the acoustic sum rule (\texttt{dynmat.x} of
{\sc quantum espresso}~\cite{Giannozzi2009,Giannozzi2017}). We consider
backscattering, in which the phonon wave vector
$\mathbf{q}=\mathbf{k}_i-\mathbf{k}_s$ is parallel to the incident light,
with direction $\hat{\mathbf{q}}$, and the polarizations $\mathbf{e}_i$ and
$\mathbf{e}_s$ of the incident and scattered light are perpendicular to
$\hat{\mathbf{q}}$. Within the Placzek
approximation~\cite{Bruesch1986,Lazzeri2003}, the nonresonant Stokes
intensity of mode $\nu$ for $\mathbf{e}_i,\mathbf{e}_s\perp\hat{\mathbf{q}}$ is
\begin{equation}
I^\nu(\hat{\mathbf{q}},\mathbf{e}_i,\mathbf{e}_s) \propto
\left|\mathbf{e}_s\cdot R^\nu(\hat{\mathbf{q}})\cdot\mathbf{e}_i\right|^2
\frac{n(\omega_{\nu\hat{\mathbf{q}}})+1}{\omega_{\nu\hat{\mathbf{q}}}},
\label{eq:placzek}
\end{equation}
with $n(\omega)=[\exp(\hbar\omega/k_BT)-1]^{-1}$ and the Raman tensor of the mode
\begin{equation}
R^\nu_{\alpha\beta}(\hat{\mathbf{q}})=\sum_{\kappa\gamma}
\frac{\partial\chi_{\alpha\beta}}{\partial u_{\kappa\gamma}}
\frac{w^\nu_{\kappa\gamma}(\hat{\mathbf{q}})}{\sqrt{M_\kappa}},\qquad
\chi_{\alpha\beta}=\frac{\varepsilon^\infty_{\alpha\beta}-\delta_{\alpha\beta}}{4\pi},
\label{eq:ramantensor}
\end{equation}
where $u_{\kappa\gamma}$ is the displacement of atom $\kappa$, of mass
$M_\kappa$, along the Cartesian direction $\gamma$. Up to a constant factor,
$\partial\chi_{\alpha\beta}/\partial u_{\kappa\gamma}$ is the third
derivative of the electronic energy with respect to two components of a
uniform electric field and one atomic displacement~\cite{Lazzeri2003}; here
it is obtained by finite differences of $\varepsilon_\infty$, as described
above. The frequencies $\omega_{\nu\hat{\mathbf{q}}}$ and orthonormal
eigenvectors $w^\nu_{\kappa\gamma}(\hat{\mathbf{q}})$ are those of the
dynamical matrix for $\mathbf{q}\to0$ along $\hat{\mathbf{q}}$, i.e., of
the analytic part plus the non-analytic term~\cite{Baroni2001}
\begin{equation}
D^{\rm na}_{\kappa\alpha,\kappa'\beta}(\hat{\mathbf{q}})=
\frac{4\pi e^2}{\Omega\sqrt{M_\kappa M_{\kappa'}}}
\frac{(\hat{\mathbf{q}}\cdot Z^*_\kappa)_\alpha\,
(\hat{\mathbf{q}}\cdot Z^*_{\kappa'})_\beta}
{\hat{\mathbf{q}}\cdot\varepsilon_\infty\cdot\hat{\mathbf{q}}},
\label{eq:nac}
\end{equation}
with $Z^*_\kappa$ the Born effective charge tensors and $\Omega$ the cell
volume. $D^{\rm na}$ is the outer product of the vector
$v_{\kappa\alpha}=(\hat{\mathbf{q}}\cdot Z^*_\kappa)_\alpha/\sqrt{M_\kappa}$
with itself, so it acts on a mode only through its dipole moment
$\sum_{\kappa}Z^*_\kappa\cdot w^\nu_{\kappa}/\sqrt{M_\kappa}$. The dipole
transforms as $B_2+E$ under $D_{2d}$, so the non-polar $A_1$, $A_2$ and $B_1$
modes carry none: they are orthogonal to $v$ for every $\hat{\mathbf{q}}$,
remain eigenvectors of the full dynamical matrix, and their frequencies and
Raman tensors do not depend on $\hat{\mathbf{q}}$. The non-analytic term
couples only the polar $B_2$ and $E$ modes, which appear as TO, LO or mixed
TO--LO modes, depending on the angle between $\hat{\mathbf{q}}$ and the $c$
axis. The spectrum is
\begin{equation}
I(\omega)=\sum_\nu I^\nu\,\frac{\Gamma/2\pi}{(\omega-\omega_{\nu\hat{\mathbf{q}}})^2+\Gamma^2/4},
\label{eq:spectrum}
\end{equation}
with a full width at half maximum $\Gamma=4$~cm$^{-1}$ and $T=300$~K.

Spectra of polycrystalline samples were computed by averaging
Eqs.~(\ref{eq:placzek}) and (\ref{eq:spectrum}) over the direction
$\hat{\mathbf{q}}$ (1200 directions), following the spherical averaging of
Ref.~\cite{Popov2020}, and summing over parallel and crossed polarizations
perpendicular to $\hat{\mathbf{q}}$, i.e., backscattering from randomly
oriented grains. Reference~\cite{Popov2020} instead averages the
polarizations independently of $\hat{\mathbf{q}}$ through the rotation
invariants of $R^\nu(\hat{\mathbf{q}})$, which corresponds to light that has
lost its direction by multiple scattering in the sample; for the present
spectra the two choices differ by at most 2\% of the $A_1$ line. For the
non-polar $A_1$ and $B_1$ modes both give the usual orientation-averaged
activity 
$45\bar a^2+7g^2$, with the isotropic invariant
$\bar a=\frac{1}{3}\sum_{\alpha}R^\nu_{\alpha\alpha}$ and the anisotropic
invariant $g^2=\frac{1}{2}\sum_{\alpha\beta}[3(R^\nu_{\alpha\beta})^2
-R^\nu_{\alpha\alpha}R^\nu_{\beta\beta}]$. For the $A_1$ modes, with
$R^\nu=\mathrm{diag}(a,a,b)$, $\bar a=(2a+b)/3$ and $g^2=(a-b)^2$.
Compared with the conventional average in which all
polar modes are placed at their TO frequencies, the long-range field lowers
the peaks of the polar modes by 30--50\% and transfers their intensity to LO
and mixed modes up to the LO frequencies; the $A_1$ lines are unchanged. The
electro-optic contribution to the LO intensities was neglected; with an
estimated second-order susceptibility it changes only the weak LO features,
by a few percent of the $A_1$ line. Both averages can be compared in Secs.~2 and 3 of the interactive
viewer~\cite{InteractiveSM}.

\section{Electronic structure}
\label{app:bands}

Figure~\ref{fig:bands} shows the HSE06 band structures, without spin--orbit
coupling, of CuInSe$_2$ and CuInS$_2$ in the CA and CH orderings and of ZnSe
and ZnS computed in the same cells. In contrast to semilocal functionals,
which close the gap of both CuInSe$_2$ and CuInS$_2$ (Fig.~\ref{fig:bands}), HSE06 yields direct gaps at $\Gamma$ of
0.76~eV (CH) and 0.65~eV (CA) for CuInSe$_2$, compared with the experimental
value of about 1.0~eV for CH~\cite{neumann1986optical}, and of 1.27~eV (CH)
and 1.19~eV (CA) for CuInS$_2$. In both compounds the gap of the CA ordering
is about 0.1~eV smaller than that of CH. The top of the valence band is
formed by antibonding Cu~$3d$--anion~$p$ states, the bottom of the conduction
band by In~$5s$--anion~$p$ states~\cite{Jaffe1983}. A finite gap is a
prerequisite for meaningful dielectric and Raman tensors; the gaps of the
ternary compounds are, however, much smaller than those of the parents
(2.22~eV for ZnSe and 3.22~eV for ZnS in the same cells), which is one
reason for the much larger Raman tensors of the ternary compounds
(Sec.~\ref{sec:ingredients}). The experimental low-temperature gaps are 1.55~eV for
CuInS$_2$~\cite{Tell1971}, and 2.82 and 3.84~eV for ZnSe and
ZnS~\cite{Madelung2004}. Spin--orbit coupling, not included here,
lowers the gap by about $\Delta_0/3$, i.e., by about 0.14~eV in
ZnSe~\cite{Madelung2004}.

\section{Phonon dispersions}
\label{app:disp}

\begin{figure}[tbp]
\includegraphics[width=\columnwidth]{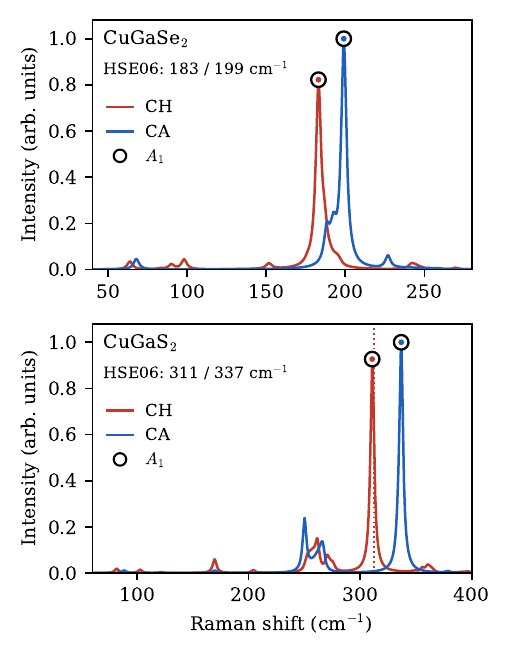}
\caption{\label{fig:ramancuga}
HSE06 Raman spectra of polycrystalline CH (red) and CA (blue) CuGaSe$_2$
(top) and CuGaS$_2$ (bottom), computed as in Fig.~\ref{fig:raman}. Circles:
the $A_1$ lines. Dotted line: measured CH $A_1$ frequency of
CuGaS$_2$~\cite{Romero2011}.}
\end{figure}

Figure~\ref{fig:dispcells} shows the HSE06 phonon dispersions of the CH and
CA orderings of CuInSe$_2$ and CuInS$_2$ along the standard paths of
Fig.~\ref{fig:bz}, $\Gamma$--$X$--$P$--$N$--$\Gamma$--$M$ for CH and
$\Gamma$--$X$--$M$--$\Gamma$--$Z$ for CA. The gray lines are ZnSe and ZnS
computed in the same cells, i.e., the zinc-blende dispersions of
Fig.~\ref{fig:dispzb} folded into the smaller Brillouin zones; their
zone-center frequencies are the parent modes listed in
Tables~\ref{tab:CHmodes} and \ref{tab:CAmodes}. The cation substitution lifts
the degeneracies of the folded bands, flattens most optical branches and
lowers the anion-only modes, among them the $A_1$ modes at $\Gamma$, by
8--18~cm$^{-1}$ with respect to their parents. The vertical steps at
$\Gamma$ in the ternary compounds are the LO--TO splitting, which in the
tetragonal structures depends on the direction from which $\Gamma$ is
approached; in the cubic parents it does not. As in Fig.~\ref{fig:dispzb},
the $\varepsilon_\infty$ of Appendix~\ref{app:comp} is used (experimental for the parents, 1.3 times the HSE06 value for the ternary compounds).
The dispersions can also be explored interactively, together with the real-space
cells and Brillouin zones, in Sec.~1 of the interactive viewer of the Supplemental
Material~\cite{InteractiveSM}.

\section{\texorpdfstring{CuGaSe$_2$}{CuGaSe₂}, \texorpdfstring{CuGaS$_2$}{CuGaS₂} and In/Ga alloying}
\label{app:family}

To check that the picture carries over to other members of the family, we
computed the phonons, Raman tensors, Born effective charges and dielectric
tensors of CuGaSe$_2$ and CuGaS$_2$ in the CH and CA structures with the same
HSE06 settings as for the indium compounds (Appendix~\ref{app:comp}),
including $\varepsilon_\infty=1.3\times$ HSE06. We present both phases even
though the total energy of the CA phase comes out 46 and 50~meV
per formula unit higher than that of the CH phase for CuGaS$_2$ and
CuGaSe$_2$, respectively. The relaxed CH lattice
constants are $a=5.658$ and $c=11.129$~\AA\ (CuGaSe$_2$) and $a=5.371$ and
$c=10.548$~\AA\ (CuGaS$_2$). The powder spectra (Fig.~\ref{fig:ramancuga})
resemble those of Fig.~\ref{fig:raman}: both phases are dominated by their
$A_1$ lines, at 183.0 (CH) and 199.0~cm$^{-1}$ (CA) in CuGaSe$_2$ and at
310.8 and 336.7~cm$^{-1}$ in CuGaS$_2$, and the two lines have similar
intensities. The CA line lies 16.0 and 25.9~cm$^{-1}$ above the CH line,
more than in the indium compounds (12.0 and 18.2~cm$^{-1}$). In contrast to
the indium compounds, the $A_1$ lines lie slightly above their parent modes, by
2--9~cm$^{-1}$; the parent separations (14.3 and 22.8~cm$^{-1}$) are thus
intermediate between those of the indium and gallium compounds. The
CH $A_1$ frequencies agree with the measured 312~cm$^{-1}$ for
CuGaS$_2$~\cite{Romero2011} and 184~cm$^{-1}$ for
CuGaSe$_2$~\cite{Rincon1992}. The dispersions and spectra of
both compounds are included in the interactive
viewer~\cite{InteractiveSM}.

In CuIn$_{1-x}$Ga$_x$Se$_2$ films, the $A_1$
line shifts from 174 to 185~cm$^{-1}$ with increasing $x$, and the shoulder
at 183~cm$^{-1}$ that is attributed to CA domains in CuInSe$_2$ becomes almost
indiscernible already for $x\geq0.3$~\cite{Xu2006}, consistent with the
higher energy cost of CA ordering in the gallium compounds. Section~4 of the
interactive viewer~\cite{InteractiveSM} interpolates the masses, force
constants and Raman tensors from the indium to the gallium compounds. This
simple interpolation gives an almost linear shift of the $A_1$ line with the
gallium content and does not describe the nonlinear shift (bowing) observed in
CuIn$_{1-x}$Ga$_x$Se$_2$ films~\cite{Xu2006}, nor the two-mode behavior of the
polar modes in the infrared spectra of CuIn$_{1-x}$Ga$_x$Se$_2$
crystals~\cite{Syrbu1997}.
A more precise modeling of the Raman spectra of the alloys would require
explicit calculations for large supercells with In and Ga randomly
distributed over the group-III sites, which account for the different local environments of the
anions and the local lattice relaxation.

\bibliography{refs}

@article{AlvarezGarcia2005,
  author  = {{\'A}lvarez-Garc{\'\i}a, J. and Barcones, B. and
             P{\'e}rez-Rodr{\'\i}guez, A. and Romano-Rodr{\'\i}guez, A. and
             Morante, J. R. and Janotti, A. and Wei, Su-Huai and Scheer, R.},
  title   = {Vibrational and crystalline properties of polymorphic
             {CuInC$_2$} ({C}={Se},{S}) chalcogenides},
  journal = {Phys. Rev. B},
  volume  = {71},
  pages   = {054303},
  year    = {2005},
  doi     = {10.1103/PhysRevB.71.054303}
}

@article{Lazewski2003,
  author  = {{\L}a{\.z}ewski, J. and Neumann, H. and Parlinski, K. and
             Lippold, G. and Stanbery, B. J.},
  title   = {Lattice dynamics of {CuAu}-ordered {CuInSe$_2$}},
  journal = {Phys. Rev. B},
  volume  = {68},
  pages   = {144108},
  year    = {2003},
  doi     = {10.1103/PhysRevB.68.144108}
}

@article{Neumann1983IR,
  author  = {Neumann, H. and Tomlinson, R. D. and Kissinger, W. and
             Avgerinos, N.},
  title   = {Polarization-dependent infrared reflectivity spectra of
             {CuInSe$_2$}},
  journal = {Phys. Status Solidi B},
  volume  = {118},
  pages   = {K51},
  year    = {1983},
  doi     = {10.1002/pssb.2221180166}
}

@article{Neumann1986IR,
  author  = {Neumann, H.},
  title   = {Lattice vibrational, thermal and mechanical properties of
             {CuInSe$_2$}},
  journal = {Sol. Cells},
  volume  = {16},
  pages   = {399},
  year    = {1986},
  doi     = {10.1016/0379-6787(86)90100-6}
}

@article{Lazewski1999,
  author  = {{\L}a{\.z}ewski, J. and Parlinski, K. and Hennion, B. and
             Fouret, R.},
  title   = {First-principles calculations of the lattice dynamics of
             {CuInSe$_2$}},
  journal = {J. Phys.: Condens. Matter},
  volume  = {11},
  pages   = {9665},
  year    = {1999},
  doi     = {10.1088/0953-8984/11/48/323}
}

@article{Derollez1999,
  author  = {Derollez, P. and Fouret, R. and Laamyem, A. and Hennion, B. and
             Gonzalez, J.},
  title   = {Lattice dynamics in copper indium diselenide by inelastic
             neutron scattering},
  journal = {J. Phys.: Condens. Matter},
  volume  = {11},
  pages   = {3987},
  year    = {1999},
  doi     = {10.1088/0953-8984/11/20/305}
}

@article{Postnikov2004,
  author  = {Postnikov, A. V. and Yakushev, M. V.},
  title   = {Lattice dynamics and stability of {CuInSe$_2$}},
  journal = {Thin Solid Films},
  volume  = {451--452},
  pages   = {141},
  year    = {2004},
  doi     = {10.1016/j.tsf.2003.11.005}
}

@article{Tanino1992,
  author  = {Tanino, Hiroshi and Maeda, Takao and Fujikake, Hideo and
             Nakanishi, H. and Endo, S. and Irie, T.},
  title   = {Raman spectra of {CuInSe$_2$}},
  journal = {Phys. Rev. B},
  volume  = {45},
  pages   = {13323},
  year    = {1992},
  doi     = {10.1103/PhysRevB.45.13323}
}

@article{Gan1976,
  author  = {Gan, J. N. and Tauc, J. and Lambrecht, V. G. and Robbins, M.},
  title   = {Raman and infrared spectra of the
             {(CuInSe$_2$)$_{1-x}$-(2ZnSe)$_x$} system},
  journal = {Phys. Rev. B},
  volume  = {13},
  pages   = {3610},
  year    = {1976},
  doi     = {10.1103/PhysRevB.13.3610}
}

@article{Stanbery2002,
  author  = {Stanbery, B. J. and Kincal, S. and Kim, S. and Chang, C. H. and
             Ahrenkiel, S. P. and Lippold, G. and Neumann, H. and
             Anderson, T. J. and Crisalle, O. D.},
  title   = {Epitaxial growth and characterization of {CuInSe$_2$}
             crystallographic polytypes},
  journal = {J. Appl. Phys.},
  volume  = {91},
  pages   = {3598},
  year    = {2002},
  doi     = {10.1063/1.1446234}
}

@article{Wei1999,
  author  = {Wei, Su-Huai and Zhang, S. B. and Zunger, A.},
  title   = {Band structure and stability of zinc-blende-based
             semiconductor polytypes},
  journal = {Phys. Rev. B},
  volume  = {59},
  pages   = {R2478},
  year    = {1999},
  doi     = {10.1103/PhysRevB.59.R2478}
}

@article{Yang2006,
  author  = {Yang, Yihan and Chen, Yit-Tsong},
  title   = {Solvothermal preparation and spectroscopic characterization of
             copper indium diselenide nanorods},
  journal = {J. Phys. Chem. B},
  volume  = {110},
  pages   = {17370},
  year    = {2006},
  doi     = {10.1021/jp062789r}
}

@article{Guc2022,
  author  = {Guc, Maxim and Bail{\'o}, Eduard and Fonoll-Rubio, Robert and
             others},
  title   = {Evaluation of defect formation in chalcopyrite compounds under
             {Cu}-poor conditions by advanced structural and vibrational
             analyses},
  journal = {Acta Mater.},
  volume  = {223},
  pages   = {117507},
  year    = {2022},
  doi     = {10.1016/j.actamat.2021.117507}
}

@article{Cheng2009ZnS,
  author  = {Cheng, Y. C. and Jin, C. Q. and Gao, F. and Wu, X. L. and Zhong, W.
             and Li, S. H. and Chu, Paul K.},
  title   = {Raman scattering study of zinc blende and wurtzite {ZnS}},
  journal = {J. Appl. Phys.},
  volume  = {106},
  pages   = {123505},
  year    = {2009},
  doi     = {10.1063/1.3270401}
}

@article{Koschel1975,
  author  = {Koschel, W. H. and Bettini, M.},
  title   = {Zone-centered phonons in {A$^{\rm I}$B$^{\rm III}$S$_2$}
             chalcopyrites},
  journal = {Phys. Status Solidi B},
  volume  = {72},
  pages   = {729},
  year    = {1975},
  doi     = {10.1002/pssb.2220720233}
}

@article{Bettini1974,
  author  = {Bettini, M. and Miller, A.},
  title   = {Optical phonons in {ZnGeP$_2$} and {CdGeP$_2$}},
  journal = {Phys. Status Solidi B},
  volume  = {66},
  pages   = {579},
  year    = {1974},
  doi     = {10.1002/pssb.2220660221}
}

@article{Blanton2017,
  author  = {Blanton, Eric W. and Hagemann, Mark and He, Keliang and
             Shan, Jie and Kash, Kathleen and Lambrecht, Walter R. L.},
  title   = {Raman study of the vibrational modes in {ZnGeN$_2$} (0001)},
  journal = {J. Appl. Phys.},
  volume  = {121},
  pages   = {055704},
  year    = {2017},
  doi     = {10.1063/1.4975040}
}

@article{Hagemann2016,
  author  = {Hagemann, Mark and Bhandari, Churna and Lambrecht, Walter R. L.},
  title   = {Vibrational modes in the {Pmc2$_1$} structure of {ZnGeN$_2$}},
  journal = {Solid State Commun.},
  volume  = {233},
  pages   = {46},
  year    = {2016},
  doi     = {10.1016/j.ssc.2016.02.013}
}

@article{Blanton2017b,
  author  = {Blanton, Eric W. and He, Keliang and Shan, Jie and Kash,
             Kathleen},
  title   = {Characterization and control of {ZnGeN$_2$} cation lattice
             ordering},
  journal = {J. Cryst. Growth},
  volume  = {461},
  pages   = {38},
  year    = {2017},
  doi     = {10.1016/j.jcrysgro.2017.01.008}
}

@article{Jaffe1983,
  author  = {Jaffe, J. E. and Zunger, Alex},
  title   = {Electronic structure of the ternary chalcopyrite
             semiconductors {CuAlS$_2$}, {CuGaS$_2$}, {CuInS$_2$},
             {CuAlSe$_2$}, {CuGaSe$_2$}, and {CuInSe$_2$}},
  journal = {Phys. Rev. B},
  volume  = {28},
  pages   = {5822},
  year    = {1983},
  doi     = {10.1103/PhysRevB.28.5822}
}

@article{Wei1992,
  author  = {Wei, Su-Huai and Ferreira, Leonardo G. and Zunger, Alex},
  title   = {First-principles calculation of the order-disorder transition
             in chalcopyrite semiconductors},
  journal = {Phys. Rev. B},
  volume  = {45},
  pages   = {2533},
  year    = {1992},
  doi     = {10.1103/PhysRevB.45.2533}
}

@article{Quayle2015,
  author  = {Quayle, P. C. and Blanton, Eric W. and Punya, Atchara and
             Junno, G. T. and He, Keliang and Han, Lei and Zhao, Hangyao and
             Shan, Jie and Lambrecht, Walter R. L. and Kash, Kathleen},
  title   = {Charge-neutral disorder and polytypes in heterovalent
             wurtzite-based ternary semiconductors: The importance of the
             octet rule},
  journal = {Phys. Rev. B},
  volume  = {91},
  pages   = {205207},
  year    = {2015},
  doi     = {10.1103/PhysRevB.91.205207}
}

@article{Baroni2001,
  author  = {Baroni, Stefano and de Gironcoli, Stefano and
             Dal Corso, Andrea and Giannozzi, Paolo},
  title   = {Phonons and related crystal properties from
             density-functional perturbation theory},
  journal = {Rev. Mod. Phys.},
  volume  = {73},
  pages   = {515},
  year    = {2001},
  doi     = {10.1103/RevModPhys.73.515}
}

@article{Giannozzi2009,
  author  = {Giannozzi, Paolo and Baroni, Stefano and Bonini, Nicola and
             others},
  title   = {{QUANTUM ESPRESSO}: a modular and open-source software project
             for quantum simulations of materials},
  journal = {J. Phys.: Condens. Matter},
  volume  = {21},
  pages   = {395502},
  year    = {2009},
  doi     = {10.1088/0953-8984/21/39/395502}
}

@article{Giannozzi2017,
  author  = {Giannozzi, P. and Andreussi, O. and Brumme, T. and others},
  title   = {Advanced capabilities for materials modelling with
             {Quantum ESPRESSO}},
  journal = {J. Phys.: Condens. Matter},
  volume  = {29},
  pages   = {465901},
  year    = {2017},
  doi     = {10.1088/1361-648X/aa8f79}
}

@article{Parlinski1997,
  author  = {Parlinski, K. and Li, Z. Q. and Kawazoe, Y.},
  title   = {First-principles determination of the soft mode in cubic
             {ZrO$_2$}},
  journal = {Phys. Rev. Lett.},
  volume  = {78},
  pages   = {4063},
  year    = {1997},
  doi     = {10.1103/PhysRevLett.78.4063}
}

@article{PhysRevB.5.5003,
  title = {{$p$--$d$} hybridization of the valence bands of {I-III-VI$_2$} compounds},
  author = {Shay, J. L. and Tell, B. and Kasper, H. M. and Schiavone, L. M.},
  journal = {Phys. Rev. B},
  volume = {5},
  issue = {12},
  pages = {5003--5005},
  numpages = {0},
  year = {1972},
  month = {Jun},
  publisher = {American Physical Society},
  doi = {10.1103/PhysRevB.5.5003},
  url = {https://link.aps.org/doi/10.1103/PhysRevB.5.5003}
}

@book{scheer2011chalcogenide,
  title={Chalcogenide photovoltaics: physics, technologies, and thin film devices},
  author={Scheer, Roland and Schock, Hans-Werner},
  year={2011},
  publisher = {Wiley-VCH}, 
  address = {Weinheim},
  doi = {10.1002/9783527633708}
}

@article{witte2008raman,
  title={Raman investigations of {Cu(In, Ga)Se$_2$} thin films with various copper contents},
  author={Witte, Wolfram and Kniese, Robert and Powalla, Michael},
  journal={Thin Solid Films},
  volume={517},
  number={2},
  pages={867--869},
  year={2008},
  publisher={Elsevier},
  doi = {10.1016/j.tsf.2008.07.011}
}

@article{neumann1986optical,
  title={Optical properties and electronic band structure of {CuInSe$_2$}},
  author={Neumann, H},
  journal={Sol. Cells},
  volume={16},
  pages={317--333},
  year={1986},
  publisher={Elsevier},
  doi = {10.1016/0379-6787(86)90092-x}
}

@article{parlak2002ab,
  title={Ab initio vibrational and dielectric properties of the chalcopyrite {CuInSe$_2$}},
  author={Parlak, Cihan and Eryi{\u{g}}it, Resul},
  journal={Phys. Rev. B},
  volume={66},
  number={16},
  pages={165201},
  year={2002},
  publisher={APS},
  doi = {10.1103/physrevb.66.165201}
}

@article{Heyd2003,
  author  = {Heyd, J. and Scuseria, G. E. and Ernzerhof, M.},
  title   = {Hybrid functionals based on a screened {Coulomb} potential},
  journal = {J. Chem. Phys.},
  volume  = {118},
  pages   = {8207},
  year    = {2003},
  doi     = {10.1063/1.1564060}
}

@article{Krukau2006,
  author  = {Krukau, A. V. and Vydrov, O. A. and Izmaylov, A. F. and Scuseria, G. E.},
  title   = {Influence of the exchange screening parameter on the performance of screened hybrid functionals},
  journal = {J. Chem. Phys.},
  volume  = {125},
  pages   = {224106},
  year    = {2006},
  doi     = {10.1063/1.2404663}
}

@article{Blum2009,
  author  = {Blum, V. and Gehrke, R. and Hanke, F. and Havu, P. and Havu, V. and Ren, X. and Reuter, K. and Scheffler, M.},
  title   = {Ab initio molecular simulations with numeric atom-centered orbitals},
  journal = {Comput. Phys. Commun.},
  volume  = {180},
  pages   = {2175},
  year    = {2009},
  doi     = {10.1016/j.cpc.2009.06.022}
}

@article{Togo2023,
  author  = {Togo, A. and Chaput, L. and Tadano, T. and Tanaka, I.},
  title   = {Implementation strategies in phonopy and phono3py},
  journal = {J. Phys.: Condens. Matter},
  volume  = {35},
  pages   = {353001},
  year    = {2023},
  doi     = {10.1088/1361-648X/acd831}
}

@article{Togo2015,
  author  = {Togo, A. and Tanaka, I.},
  title   = {First principles phonon calculations in materials science},
  journal = {Scr. Mater.},
  volume  = {108},
  pages   = {1},
  year    = {2015},
  doi     = {10.1016/j.scriptamat.2015.07.021}
}

@article{Hinuma2017,
  author  = {Hinuma, Y. and Pizzi, G. and Kumagai, Y. and Oba, F. and Tanaka, I.},
  title   = {Band structure diagram paths based on crystallography},
  journal = {Comput. Mater. Sci.},
  volume  = {128},
  pages   = {140},
  year    = {2017},
  doi     = {10.1016/j.commatsci.2016.10.015}
}

@article{Togo2024spglib,
  author  = {Togo, A. and Shinohara, K. and Tanaka, I.},
  title   = {Spglib: a software library for crystal symmetry search},
  journal = {Sci. Technol. Adv. Mater.: Methods},
  volume  = {4},
  pages   = {2384822},
  year    = {2024},
  doi     = {10.1080/27660400.2024.2384822},
  note    = {arXiv:1808.01590}
}

@article{Irwin1972,
  author  = {Irwin, J. C. and LaCombe, J.},
  title   = {Phonon dispersion in {ZnSe}},
  journal = {Can. J. Phys.},
  volume  = {50},
  pages   = {2596},
  year    = {1972},
  doi     = {10.1139/p72-346}
}

@article{Romero2011,
  title = {{Electronic and phononic properties of the chalcopyrite CuGaS${}_{2}$}},
  author = {Romero, A. H. and Cardona, M. and Kremer, R. K. and Lauck, R. and Siegle, G. and Hoch, C. and Mu{\~n}oz, A. and Schindler, A.},
  journal = {Phys. Rev. B},
  volume = {83},
  issue = {19},
  pages = {195208},
  numpages = {9},
  year = {2011},
  month = {May},
  publisher = {American Physical Society},
  doi = {10.1103/PhysRevB.83.195208},
  url = {https://link.aps.org/doi/10.1103/PhysRevB.83.195208}
}

@article{Mintairov1999,
  author  = {Mintairov, A. M. and Sadchikov, N. A. and Sauncy, T. and Holtz, M.
             and Seryogin, G. A. and Nikishin, S. A. and Temkin, H.},
  title   = {Vibrational {R}aman and infrared studies of ordering in epitaxial {ZnSnP$_2$}},
  journal = {Phys. Rev. B},
  volume  = {59},
  pages   = {15197},
  year    = {1999},
  doi     = {10.1103/PhysRevB.59.15197}
}

@misc{InteractiveSM,
  note = {See Supplemental Material at
          \url{https://ljwirtz.github.io/raman_chalc_cuau/ch_ca_interactive_viewer.html}
          for an interactive viewer with four Sections (tabs):
          Sec.~1, Supercells and Phonons (the CH and CA supercells, Brillouin
          zones and phonon dispersions with animated phonon modes and their
          symmetry labels); Sec.~2, Zone Folding (the continuous zone folding of
          the Raman spectrum from the zinc-blende parents to the ternary
          compounds); Sec.~3, Raman Spectra of Oriented Samples (the
          polarized Raman spectra of single crystals and powders); and Sec.~4,
          From Indium to Gallium (the Raman spectra interpolated from CuInSe$_2$
          to CuGaSe$_2$ and from CuInS$_2$ to CuGaS$_2$).}
}

@inproceedings{VCPKVO_HPCCT22,
    title        = {{Management of an Academic HPC \& Research Computing Facility: The ULHPC Experience 2.0}},
    author       = {S. Varrette and H. Cartiaux and S. Peter and E. Kieffer and T. Valette and A. Olloh},
    year         = 2022,
    month        = {July},
    booktitle    = {Proc. of the 6th ACM High Performance Computing and Cluster Technologies Conf. (HPCCT 2022)},
    publisher    = {Association for Computing Machinery (ACM)},
    address      = {Fuzhou, China},
    doi = {10.1145/3560442.3560445}, 
    pages = {14--24},
    isbn         = {978-1-4503-9664-6}
}

@article{Vidal2010,
  title = {Strong Interplay between Structure and Electronic Properties in $\mathrm{CuIn}(\mathbf{S},\mathrm{Se}{)}_{2}$: A First-Principles Study},
  author = {Vidal, Julien and Botti, Silvana and Olsson, P{\"a}r and Guillemoles, Jean-Fran{\ifmmode \mbox{\c{c}}\else \c{c}\fi{}}ois and Reining, Lucia},
  journal = {Phys. Rev. Lett.},
  volume = {104},
  issue = {5},
  pages = {056401},
  numpages = {4},
  year = {2010},
  month = {Feb},
  publisher = {American Physical Society},
  doi = {10.1103/PhysRevLett.104.056401},
  url = {https://link.aps.org/doi/10.1103/PhysRevLett.104.056401}
}

@article{Pohl2013,
  author  = {Pohl, J. and Albe, K.},
  title   = {Intrinsic point defects in {CuInSe$_2$} and {CuGaSe$_2$} as
             seen via screened-exchange hybrid density functional theory},
  journal = {Phys. Rev. B},
  volume  = {87},
  pages   = {245203},
  year    = {2013},
  doi     = {10.1103/PhysRevB.87.245203}
}

@article{Abrahams1973,
  author  = {Abrahams, S. C. and Bernstein, J. L.},
  title   = {Piezoelectric nonlinear optic {CuGaS$_2$} and {CuInS$_2$}
             crystal structure: Sublattice distortion in
             {A$^{\rm I}$B$^{\rm III}$C$_2^{\rm VI}$} and
             {A$^{\rm II}$B$^{\rm IV}$C$_2^{\rm V}$} type chalcopyrites},
  journal = {J. Chem. Phys.},
  volume  = {59},
  pages   = {5415},
  year    = {1973},
  doi     = {10.1063/1.1679891}
}

@book{Madelung2004,
  author    = {Madelung, O.},
  title     = {Semiconductors: Data Handbook},
  edition   = {3rd},
  publisher = {Springer},
  address   = {Berlin},
  year      = {2004},
  doi       = {10.1007/978-3-642-18865-7}
}

@article{Tell1971,
  author  = {Tell, B. and Shay, J. L. and Kasper, H. M.},
  title   = {Electrical properties, optical properties, and band structure
             of {CuGaS$_2$} and {CuInS$_2$}},
  journal = {Phys. Rev. B},
  volume  = {4},
  pages   = {2463},
  year    = {1971},
  doi     = {10.1103/PhysRevB.4.2463}
}

@article{Rincon1992,
  author  = {Rinc{\'o}n, C. and Ram{\'\i}rez, F. J.},
  title   = {Lattice vibrations of {CuInSe$_2$} and {CuGaSe$_2$} by
             {R}aman microspectrometry},
  journal = {J. Appl. Phys.},
  volume  = {72},
  pages   = {4321},
  year    = {1992},
  doi     = {10.1063/1.352195}
}

@article{Paszkowicz2004,
  author  = {Paszkowicz, W. and Lewandowska, R. and Bacewicz, R.},
  title   = {Rietveld refinement for {CuInSe$_2$} and {CuIn$_3$Se$_5$}},
  journal = {J. Alloys Compd.},
  volume  = {362},
  pages   = {241},
  year    = {2004},
  doi     = {10.1016/S0925-8388(03)00592-9}
}

@article{Siebentritt2017,
  author  = {Siebentritt, Susanne},
  title   = {Chalcopyrite compound semiconductors for thin film solar cells},
  journal = {Curr. Opin. Green Sustain. Chem.},
  volume  = {4},
  pages   = {1--7},
  year    = {2017},
  doi     = {10.1016/j.cogsc.2017.02.001}
}

@article{Siebentritt2023,
  author  = {Siebentritt, Susanne and Weiss, Thomas Paul},
  title   = {Chalcopyrite solar cells---state-of-the-art and options for improvement},
  journal = {Sci. China Phys. Mech. Astron.},
  volume  = {66},
  number  = {1},
  pages   = {217301},
  year    = {2023},
  doi     = {10.1007/s11433-022-2001-4}
}

@article{Shukla2021,
  author  = {Shukla, Sudhanshu and Sood, Mohit and Adeleye, Damilola and Peedle, Sean and Kusch, Gunnar and Dahliah, Diana and Melchiorre, Michele and Rignanese, Gian-Marco and Hautier, Geoffroy and Oliver, Rachel and Siebentritt, Susanne},
  title   = {Over 15\% efficient wide-band-gap {Cu(In,Ga)S$_2$} solar cell: Suppressing bulk and interface recombination through composition engineering},
  journal = {Joule},
  volume  = {5},
  number  = {7},
  pages   = {1816--1831},
  year    = {2021},
  doi     = {10.1016/j.joule.2021.05.004}
}

@article{Adeleye2025,
  author  = {Adeleye, Damilola and Sood, Mohit and Valluvar Oli, Arivazhagan and T{\"o}rndahl, Tobias and Hultqvist, Adam and Vanderhaegen, Aline and Lanzoni, Evandro Martin and Hu, Yucheng and Kusch, Gunnar and Melchiorre, Michele and Redinger, Alex and Oliver, Rachel A. and Siebentritt, Susanne},
  title   = {Wide-bandgap {Cu(In,Ga)S$_2$} solar cell: Mitigation of composition segregation in high {Ga} films for better efficiency},
  journal = {Small},
  volume  = {21},
  number  = {8},
  pages   = {2405221},
  year    = {2025},
  doi     = {10.1002/smll.202405221}
}

@article{Weiss2025,
  author  = {Weiss, Thomas Paul and Sood, Mohit and Vanderhaegen, Aline and Siebentritt, Susanne},
  title   = {{CuIn(Se,Te)$_2$} absorbers with bandgaps $<1$~{eV} for bottom cells in tandem applications},
  journal = {Prog. Photovolt.: Res. Appl.},
  volume  = {33},
  number  = {2},
  pages   = {253--264},
  year    = {2025},
  doi     = {10.1002/pip.3851}
}

@article{Keller2024,
  author  = {Keller, Jan and Kiselman, Klara and Donzel-Gargand, Olivier and Martin, Natalia M. and Babucci, Melike and Lundberg, Olle and Wallin, Erik and Stolt, Lars and Edoff, Marika},
  title   = {High-concentration silver alloying and steep back-contact gallium grading enabling copper indium gallium selenide solar cell with 23.6\% efficiency},
  journal = {Nat. Energy},
  volume  = {9},
  number  = {4},
  pages   = {467--478},
  year    = {2024},
  doi     = {10.1038/s41560-024-01472-3}
}

@article{Nakamura2019,
  author  = {Nakamura, Motoshi and Yamaguchi, Koji and Kimoto, Yoshinori and Yasaki, Yusuke and Kato, Takuya and Sugimoto, Hiroki},
  title   = {Cd-free {Cu(In,Ga)(Se,S)$_2$} thin-film solar cell with record efficiency of 23.35\%},
  journal = {IEEE J. Photovolt.},
  volume  = {9},
  number  = {6},
  pages   = {1863--1867},
  year    = {2019},
  doi     = {10.1109/JPHOTOV.2019.2937218}
}

@article{Jackson2016,
  author  = {Jackson, Philip and Wuerz, Roland and Hariskos, Dimitrios and Lotter, Erwin and Witte, Wolfram and Powalla, Michael},
  title   = {Effects of heavy alkali elements in {Cu(In,Ga)Se$_2$} solar cells with efficiencies up to 22.6\%},
  journal = {Phys. Status Solidi RRL},
  volume  = {10},
  number  = {8},
  pages   = {583--586},
  year    = {2016},
  doi     = {10.1002/pssr.201600199}
}

@article{Chirila2013,
  author  = {Chiril{\u{a}}, Adrian and Reinhard, Patrick and Pianezzi, Fabian and Bloesch, Patrick and Uhl, Alexander R. and Fella, Carolin and Kranz, Lukas and Keller, Debora and Gretener, Christina and Hagendorfer, Harald and Jaeger, Dominik and Erni, Rolf and Nishiwaki, Shiro and Buecheler, Stephan and Tiwari, Ayodhya N.},
  title   = {Potassium-induced surface modification of {Cu(In,Ga)Se$_2$} thin films for high-efficiency solar cells},
  journal = {Nat. Mater.},
  volume  = {12},
  number  = {12},
  pages   = {1107--1111},
  year    = {2013},
  doi     = {10.1038/nmat3789}
}

@article{Jost2022,
  author  = {Jo{\v{s}}t, Marko and K{\"o}hnen, Eike and Al-Ashouri, Amran and Bertram, Tobias and Tom{\v{s}}i{\v{c}}, {\v{S}}pela and Magomedov, Artiom and Kasparavicius, Ernestas and Kodalle, Tim and Lipov{\v{s}}ek, Benjamin and Getautis, Vytautas and Schlatmann, Rutger and Kaufmann, Christian A. and Albrecht, Steve and Topi{\v{c}}, Marko},
  title   = {Perovskite/{CIGS} tandem solar cells: From certified 24.2\% toward 30\% and beyond},
  journal = {ACS Energy Lett.},
  volume  = {7},
  number  = {4},
  pages   = {1298--1307},
  year    = {2022},
  doi     = {10.1021/acsenergylett.2c00274}
}

@article{Hiroi2016,
  author  = {Hiroi, Homare and Iwata, Yasuaki and Adachi, Shunsuke and Sugimoto, Hiroki and Yamada, Akira},
  title   = {New world-record efficiency for pure-sulfide {Cu(In,Ga)S$_2$} thin-film solar cell with {Cd}-free buffer layer via {KCN}-free process},
  journal = {IEEE J. Photovolt.},
  volume  = {6},
  number  = {3},
  pages   = {760--763},
  year    = {2016},
  doi     = {10.1109/JPHOTOV.2016.2537540}
}

@article{Petrov2015,
  author  = {Petrov, Valentin},
  title   = {Frequency down-conversion of solid-state laser sources to the mid-infrared spectral range using non-oxide nonlinear crystals},
  journal = {Prog. Quantum Electron.},
  volume  = {42},
  pages   = {1--106},
  year    = {2015},
  doi     = {10.1016/j.pquantelec.2015.04.001}
}

@article{Boyd1972,
  author  = {Boyd, G. D. and Kasper, H. M. and McFee, J. H. and Storz, F. G.},
  title   = {Linear and nonlinear optical properties of some ternary selenides},
  journal = {IEEE J. Quantum Electron.},
  volume  = {8},
  number  = {12},
  pages   = {900--908},
  year    = {1972},
  doi     = {10.1109/JQE.1972.1076900}
}

@article{Leach2016,
  author  = {Leach, Alice D. P. and Macdonald, Janet E.},
  title   = {Optoelectronic properties of {CuInS$_2$} nanocrystals and their origin},
  journal = {J. Phys. Chem. Lett.},
  volume  = {7},
  number  = {3},
  pages   = {572--583},
  year    = {2016},
  doi     = {10.1021/acs.jpclett.5b02211}
}

@article{Meinardi2015,
  author  = {Meinardi, Francesco and McDaniel, Hunter and Carulli, Francesco and Colombo, Annalisa and Velizhanin, Kirill A. and Makarov, Nikolay S. and Simonutti, Roberto and Klimov, Victor I. and Brovelli, Sergio},
  title   = {Highly efficient large-area colourless luminescent solar concentrators using heavy-metal-free colloidal quantum dots},
  journal = {Nat. Nanotechnol.},
  volume  = {10},
  number  = {10},
  pages   = {878--885},
  year    = {2015},
  doi     = {10.1038/nnano.2015.178}
}

@article{Moodelly2019,
  author  = {Moodelly, Davina and Kowalik, Patrycja and Bujak, Piotr and Pron, Adam and Reiss, Peter},
  title   = {Synthesis, photophysical properties and surface chemistry of chalcopyrite-type semiconductor nanocrystals},
  journal = {J. Mater. Chem. C},
  volume  = {7},
  number  = {38},
  pages   = {11665--11709},
  year    = {2019},
  doi     = {10.1039/C9TC03875B}
}

@article{Schorr2007,
  author  = {Schorr, Susan},
  title   = {Structural aspects of adamantine like multinary chalcogenides},
  journal = {Thin Solid Films},
  volume  = {515},
  number  = {15},
  pages   = {5985--5991},
  year    = {2007},
  doi     = {10.1016/j.tsf.2006.12.100}
}

@article{Schorr2005,
  author  = {Schorr, S. and Tovar, M. and Sheptyakov, D. and Keller, L. and Geandier, G.},
  title   = {Crystal structure and cation distribution in the solid solution series {2(ZnX)--CuInX$_2$} ({X} = {S}, {Se}, {Te})},
  journal = {J. Phys. Chem. Solids},
  volume  = {66},
  number  = {11},
  pages   = {1961--1965},
  year    = {2005},
  doi     = {10.1016/j.jpcs.2005.09.035}
}

@article{Rudigier2003,
  author  = {Rudigier, E. and Luck, I. and Scheer, R.},
  title   = {Quality assessment of {CuInS$_2$}-based solar cells by {Raman} scattering},
  journal = {Appl. Phys. Lett.},
  volume  = {82},
  number  = {24},
  pages   = {4370--4372},
  year    = {2003},
  doi     = {10.1063/1.1582362}
}

@article{AlvarezGarcia2003,
  author  = {{\'A}lvarez-Garc{\'\i}a, J. and Rudigier, E. and Rega, N. and Barcones, B. and Scheer, R. and P{\'e}rez-Rodr{\'\i}guez, A. and Romano-Rodr{\'\i}guez, A. and Morante, J. R.},
  title   = {Growth process monitoring and crystalline quality assessment of {CuInS(Se)$_2$} based solar cells by {Raman} spectroscopy},
  journal = {Thin Solid Films},
  volume  = {431--432},
  pages   = {122--125},
  year    = {2003},
  doi     = {10.1016/S0040-6090(03)00192-5}
}

@article{AlvarezGarcia2002,
  author  = {{\'A}lvarez-Garc{\'\i}a, J. and P{\'e}rez-Rodr{\'\i}guez, A. and Barcones, B. and Romano-Rodr{\'\i}guez, A. and Morante, J. R. and Janotti, A. and Wei, Su-Huai and Scheer, R.},
  title   = {Polymorphism in {CuInS$_2$} epilayers: Origin of additional {Raman} modes},
  journal = {Appl. Phys. Lett.},
  volume  = {80},
  number  = {4},
  pages   = {562--564},
  year    = {2002},
  doi     = {10.1063/1.1435800}
}

@misc{Carbogno2025,
  author  = {Carbogno, C. and Rybin, N. and Panahian Jand, S. and Akkoush, A. and Mera Acosta, C. and Yuan, Z. and Rossi, M.},
  title   = {Polarisation, {B}orn Effective Charges, and Topological Invariants via a {B}erry-Phase Approach},
  year    = {2025},
  doi     = {10.48550/arXiv.2501.02550},
  note    = {arXiv:2501.02550}
}

@article{Popov2020,
  author  = {Popov, M. N. and Spitaler, J. and Veerapandiyan, V. K. and Bousquet, E. and Hlinka, J. and Deluca, M.},
  title   = {Raman spectra of fine-grained materials from first principles},
  journal = {npj Comput. Mater.},
  volume  = {6},
  pages   = {121},
  year    = {2020},
  doi     = {10.1038/s41524-020-00395-3}
}

@article{Lazzeri2003,
  author = {Lazzeri, Michele and Mauri, Francesco},
  title = {First-Principles Calculation of Vibrational {R}aman Spectra in Large Systems: Signature of Small Rings in Crystalline {SiO$_2$}},
  journal = {Phys. Rev. Lett.},
  volume = {90},
  pages = {036401},
  year = {2003},
  doi = {10.1103/PhysRevLett.90.036401}
}

@book{Bruesch1986,
  author = {Br{\"u}esch, Peter},
  title = {Phonons: Theory and Experiments {II}},
  publisher = {Springer},
  address = {Berlin},
  year = {1986}
}

@article{Xu2006,
  author  = {Xu, Chuan-Ming and Sun, Yun and Li, Feng-Yan and Zhang, Li and Xue, Yu-Ming and He, Qing and Liu, Hong-Tu},
  title   = {Nonlinear Shift of the {R}aman {A}$_1$ Mode in {G}a-Incorporated {CuInSe}$_2$ Thin Films},
  journal = {Chin. Phys. Lett.},
  volume  = {23},
  number  = {4},
  pages   = {1002},
  year    = {2006},
  doi = {10.1088/0256-307X/23/4/066}
}

@article{Syrbu1997,
  author  = {Syrbu, N. N. and Bogdanash, M. and Tezlevan, V. E. and Mushcutariu, I.},
  title   = {Lattice vibrations in {CuIn}$_{1-x}${Ga}$_x${Se}$_2$ crystals},
  journal = {Physica B},
  volume  = {229},
  pages   = {199},
  year    = {1997},
  doi     = {10.1016/S0921-4526(96)00512-1}
}

@article{Ramanujam2017Jun,
	author = {Ramanujam, Jeyakumar and Singh, Udai P.},
	title = {{Copper indium gallium selenide based solar cells {\textendash} a review}},
	journal = {Energy Environ. Sci.},
	volume = {10},
	number = {6},
	pages = {1306--1319},
	year = {2017},
	month = jun,
	issn = {1754-5692},
	publisher = {The Royal Society of Chemistry},
	doi = {10.1039/c7ee00826k}
}

@article{OLeary2024,
  author  = {O'Leary, Willis and Grumet, Manuel and Kaiser, Waldemar and
             Bu{\v{c}}ko, Tom{\'a}{\v{s}} and Rupp, Jennifer L. M. and Egger, David A.},
  title   = {Rapid Characterization of Point Defects in Solid-State Ion Conductors
             Using {Raman} Spectroscopy, Machine-Learning Force Fields, and Atomic
             {Raman} Tensors},
  journal = {J. Am. Chem. Soc.},
  volume  = {146},
  pages   = {26863},
  year    = {2024},
  doi     = {10.1021/jacs.4c07812}
}
\end{document}